\documentclass[11pt,a4paper]{article}

\usepackage[margin=1in]{geometry}

\usepackage[T1]{fontenc}
\usepackage[UKenglish]{babel}

\usepackage{mathtools,amsthm}
\usepackage{newtxtext,newtxmath,microtype}

\usepackage{tikz,enumitem,booktabs}
\usepackage{float}
\usetikzlibrary{arrows.meta}
\usepackage[font=small]{caption}
\usepackage[compact]{titlesec}
\usepackage[hidelinks,unicode]{hyperref}
\hypersetup{pdftitle={Nearly Optimal Awake Complexity of Self-Stabilizing Maximal Matching},
  pdfauthor={Wojciech Wawrzyniak}}
\AddToHook{cmd/thebibliography/after}{\setlength{\itemsep}{0pt}}
\newtheorem{theorem}{Theorem}[section]
\newtheorem{lemma}[theorem]{Lemma}
\newtheorem{fact}[theorem]{Fact}
\theoremstyle{definition}
\newtheorem{definition}[theorem]{Definition}
\newcommand{\Match}{\mbox{\textsc{Match}}}
\newcommand{\MatchPlus}{\mbox{\textsc{Match}$^{+}$}}
\setlist[enumerate]{leftmargin=*,itemsep=2pt,topsep=4pt,parsep=0pt}
\makeatletter\@beginparpenalty=0 \@endparpenalty=0 \@itempenalty=0 \makeatother
\makeatletter
\def\thm@space@setup{\thm@preskip=7pt plus 2pt minus 2pt \thm@postskip=\thm@preskip}
\makeatother
\title{\bfseries Nearly Optimal Awake Complexity\\of Self-Stabilizing Maximal Matching}
\author{\large Wojciech Wawrzyniak}
\date{\normalsize Adam Mickiewicz University, Poznań, Poland}

\begin{document}

\makeatletter
\begin{center}
{\LARGE\@title\par}
\medskip
{\@author\par}
\smallskip
{\@date\par}
\end{center}
\makeatother
\begin{abstract}\normalsize
How often does a node have to wake up to repair a maximal matching after a fault? We study this number, known as the awake complexity, in the self-stabilizing SLEEPING model of Fages, Johnen and Rabie~\cite{FJR26}. In this model, nodes save energy by sleeping most of the time. When they wake up, they can read the public states of their neighbours, even of those that are still asleep. A fault can change the whole memory of the network, including the clocks that decide when to wake up.

We show that the answer is the maximum degree~$\Delta$, up to at most two additional wake-ups. Our main algorithm is deterministic, has four short rules and needs at most $\Delta+3$ wake-ups per node. We also give a five-rule variant that lowers this bound by one wake-up per node, to~$\Delta+2$. The previous bound was $O(\Delta^2)$~\cite{FJR26}. Besides its clock, each node stores only one pointer and a status with at most four values.

We also prove that, apart from the trivial case of isolated nodes and single edges ($\Delta\le1$), every algorithm needs at least~$\Delta$ wake-ups per node in the worst case, even if memory is unlimited and all identifiers are different.

If $\Delta$ is fixed, a fault can force a constant fraction of all nodes in some large trees to wake up at least $\Delta$ times. For randomized algorithms, the same bound holds for the expected number of such nodes.
\end{abstract}
\setlength{\abovedisplayskip}{6pt plus 2pt minus 2pt}
\setlength{\belowdisplayskip}{6pt plus 2pt minus 2pt}
\setlength{\belowdisplayshortskip}{4pt plus 2pt minus 2pt}

\section{Introduction}

\subsection{Motivation}

How much energy does a network use just to check that everything still works? A distributed system may run for years with very few faults. If each node checks its neighbours in every round, it may spend most of its energy confirming that nothing has changed.

A node can save energy by sleeping between checks. But suppose a fault changes its state just after it goes to sleep. The node cannot act until it wakes up again, and no signal tells it that something went wrong. In a self-stabilizing system, the nodes must deal with such faults on their own. Once the faults stop, the network must recover from any starting state.

Sleeping longer can save energy, but it can also slow down recovery. To study this balance, we use the self-stabilizing SLEEPING model of Fages, Johnen and Rabie~\cite{FJR26}. When the network is stable, we ask how often each node wakes. After a fault, we count the rounds until the whole network recovers and the wake-ups of each node during that time.

To see the difference, suppose two neighbouring nodes need to form a pair after a fault. The first to wake up asks the other to be its partner. It could check for a reply in every round, but what would it learn while its neighbour is still asleep? Instead, the first node can go back to sleep because its request remains visible. When the second node wakes up, it can read and accept the request. Many rounds may pass before the pair forms, even though each node wakes only once.

But how long should the first node sleep? It cannot see its neighbour's clock, so it may wake up too soon to get a reply. In a larger network, waiting too long can also delay the repair, because the neighbour may choose someone else while the first node sleeps. The sooner the first node learns this, the sooner it can try another neighbour. If a node has many neighbours, it may have to decide again and again.

How many times does a node have to wake up before the whole network has a maximal matching again? In this paper, we answer this question up to a small additive constant.

\subsection{Contribution}

The answer to our question is~$\Delta$ (which denotes the maximum degree of the network), up to at most two additional wake-ups.
\begin{center}
\emph{$\Delta+2$ wake-ups per node are always enough.\\
For $\Delta\ge2$, no algorithm can always succeed with fewer than~$\Delta$.}
\end{center}
The second statement is not only about a few unlucky nodes. We show that for every fixed $\Delta\ge2$, a fault in some large trees can force a constant fraction of all nodes to wake up at least $\Delta$ times.

Our main algorithm is deterministic and has four short rules. Besides its clock, each node stores one pointer and a status with three values. All nodes know an integer~$M$ that is larger than every identifier, but they do not have to know~$\Delta$. It is enough that the identifiers are \textbf{locally different}, which means that every node and its neighbours have different identifiers.
\begin{theorem}\label{thm:upper}
There are two deterministic self-stabilizing algorithms for maximal matching such that
\begin{enumerate}[label=(\alph*),nosep]
\item the first algorithm stabilizes within $2\Delta+4$ wake-ups per node and $2M(\Delta+2)$ rounds,
\item the second algorithm stabilizes within $\Delta+3$ wake-ups per node and $M^2(\Delta+2)$ rounds.
\end{enumerate}
\end{theorem}
\noindent The two versions differ only in how long the nodes sleep. Shorter sleep intervals in~(a) give a smaller upper bound on the number of rounds. Longer intervals in~(b) lower the bound on wake-ups per node from $2\Delta+4$ to $\Delta+3$.

If we allow more rounds for recovery, we can reduce the bound in Theorem~\ref{thm:upper}(b) from $\Delta+3$ to $\Delta+2$ wake-ups per node. Just after a fault, a node may accept a request in the same round that the sender turns to another neighbour. In version~(b), the node that accepted the request discovers only $M^2$ rounds later that it has no partner. A fourth status value lets it wake up sooner to check whether the pair has formed. Although this saves only one wake-up, it is interesting from a theoretical point of view, because it leaves a gap of at most two to our lower bound of~$\Delta$.
\begin{theorem}\label{thm:stronger}
There is a deterministic self-stabilizing algorithm for maximal matching that stabilizes within $\Delta+2$ wake-ups per node and $2M^2(\Delta+1)$ rounds.
\end{theorem}
\noindent We describe this algorithm and prove the theorem in Appendix~\ref{app:stronger}. Because the rules and the proof are longer, the main part of the paper is about the simpler algorithm.

Can a different algorithm use far fewer wake-ups? A node could try to save energy by sleeping until its neighbours have collected enough information for it. We show that some nodes still have to wake up at least $\Delta$ times, even if all nodes have unlimited memory and know~$\Delta$.
\begin{theorem}\label{thm:lower}
Let $\Delta\ge2$ and $M>4\Delta$. No deterministic self-stabilizing algorithm for maximal matching always stabilizes within $\Delta-1$ wake-ups per node. Moreover, for each such algorithm and every large enough~$n$, a fault in some $n$-node graph of maximum degree~$\Delta$ can force $\Omega(n)$ nodes to wake up at least $\Delta$ times by the time the network stabilizes.
\end{theorem}
\noindent The proof uses only trees, so the lower bound is true even for algorithms that have to work only on trees of maximum degree at most~$\Delta$. The next theorem gives the same lower bound for randomized algorithms, even if all identifiers are different and the nodes know~$n$.
\begin{theorem}\label{thm:different}
Let $\Delta\ge2$. For every large enough~$n$ and every randomized self-stabilizing algorithm for maximal matching with the identifiers $1,\ldots,n$, a fault in some $n$-node graph of maximum degree~$\Delta$ can force $\Omega(n)$ nodes in expectation to wake up at least $\Delta$ times by the time the network stabilizes.
\end{theorem}
\noindent The constant in $\Omega(n)$ depends only on~$\Delta$, even if there is a different algorithm for each~$n$. The expected value refers to the random bits of the algorithm, and the network has to stabilize with probability~$1$. The proof in Appendix~\ref{app:different} again uses only trees of maximum degree at most~$\Delta$.

In Table~\ref{tab:results}, we compare our results with the previously known ones~\cite{FJR26}. The nodes of a stable network still wake up regularly to check for new faults, and we call the time between two such wake-ups the check interval. With check intervals of the same order as in~\cite{FJR26}, our main algorithm needs $O(\Delta)$ instead of $O(\Delta^2)$ wake-ups per node and $O(\Delta M\log M)$ instead of $O(\Delta^2M\log M)$ rounds. With longer check intervals, we can save even more wake-ups at the cost of more rounds. All our theorems are verified in Lean~4.
\begin{center}
\small\setlength{\tabcolsep}{5pt}
\begin{tabular}{@{}llccc@{}}
\toprule
Result & Memory besides the clock & Check interval & Wake-ups & Rounds\\\midrule
Fages et al.~\cite{FJR26} & two pointers, status, flag & $\Theta(M\log M)$ & $O(\Delta^2)$ & $O(\Delta^2M\log M)$\\\midrule
Theorem~\ref{thm:general} & one pointer, status & $\Theta(M\log M)$ & $O(\Delta)$ & $O(\Delta M\log M)$\\
Theorem~\ref{thm:upper}(a) & one pointer, status & $\Theta(M)$ & $2\Delta+4$ & $2M(\Delta+2)$\\
Theorem~\ref{thm:upper}(b) & one pointer, status & $\Theta(M^2)$ & $\Delta+3$ & $M^2(\Delta+2)$\\
Theorem~\ref{thm:stronger} & one pointer, status & $\Theta(M^2)$ & $\Delta+2$ & $2M^2(\Delta+1)$\\\midrule
\multicolumn{5}{@{}l}{\textbf{Lower bounds for every algorithm}}\\
Theorems~\ref{thm:lower} and~\ref{thm:different} & unlimited & any & at least $\Delta$ & any\\
\bottomrule
\end{tabular}
\par\nobreak
\captionof{table}{Maximal matching in the self-stabilizing SLEEPING model, with wake-ups per node}\label{tab:results}
\end{center}

\subsection{Main ideas}

Both our algorithm and our lower bound are based on the same idea, namely that a node can deal with only one neighbour per wake-up. In the algorithm, each unsuccessful request of a node rules out one of its at most $\Delta$ neighbours. For the lower bound, we show that in the worst case, no algorithm makes faster progress.

The algorithm works with requests and answers. A node without a partner sends a request to a neighbour that is a \emph{candidate}, which means that it waits for requests. If there is no such neighbour, the node becomes a candidate itself. When a candidate wakes up and finds requests, it accepts one of them. Unless a fault has just happened, the two nodes then form a pair that lasts forever. The other senders see at their next wake-up that this neighbour is taken, so they never ask it again. A request therefore either leads to a pair or rules out one neighbour for good, and at most $\Delta$ requests of a node can fail. Together with the time to correct wrong states and clocks after a fault, the network needs at most $\Delta+2$ times the longest sleep of a node. In version~(a) of Theorem~\ref{thm:upper}, a candidate may wake up almost twice during this longest sleep, which leads to $2\Delta+4$ wake-ups. In version~(b), all nodes sleep for almost the same time, and $\Delta+3$ wake-ups are enough.

A request is useful only if the answer is there when its sender wakes up again. For this reason, candidates sleep for a shorter time than all other nodes. This would still not be enough if a node could become a candidate while a sleeping neighbour already waits for its answer, because the neighbour might wake up first. In our algorithm, this cannot happen, because a node that is not a candidate always sleeps for the longest possible time before it becomes one. During this time, each neighbour has been awake at least once and has seen that the node is not a candidate, so no neighbour waits for its answer.

For the lower bound, we go back in time from finished matchings. We run an arbitrary algorithm on infinite trees in which every node has $\Delta$ neighbours, and we stop it just before any node wakes up for the $\Delta$-th time. Our goal is to show that in at least one of these trees, the matching is not finished yet. If it were finished in all of them, every node would have a simple plan. A node with a partner would \emph{reserve} this partner, and a node without a partner would \emph{warn} all its $\Delta$ neighbours that they need other partners.

We then undo the wake-ups one after another. Each time, a node forgets what it has just read, so it may have to change its plan. The central step of our proof is Lemma~\ref{lem:undo}, which shows that the node loses at most one warning. Since no node has woken up more than $\Delta-1$ times, every node would still reserve or warn at least one neighbour at the very beginning. At this moment, however, a node knows only its own identifier and those of its neighbours, and we show by counting that this is not enough for such a plan.

From this result, we build a finite tree in which many nodes wake up $\Delta$ times. We cut parts out of the infinite trees and join them. One part keeps the network from stabilizing, and all other parts are copies of the surroundings of a node that is about to wake up for the $\Delta$-th time. Information travels over at most one edge per round, so the nodes in the middle of a part do not notice the cut. In Appendix~\ref{app:different}, we extend this construction to randomized algorithms and networks in which all identifiers are different.

\subsection{Related work}\label{sec:related}

Chatterjee et al.~\cite{CGP20} introduced the sleeping model in 2020 for networks without faults. All nodes start together, and two neighbours can exchange messages whenever both are awake. Since then, many problems have been solved with very few wake-ups. In connected networks with arbitrarily long messages, $O(\log n)$ wake-ups are enough for every decidable problem~\cite{BM21}, and $O(\sqrt{\log n}\cdot\log^* n)$ for some problems such as maximal independent set~\cite{BFOR25}. For matchings, a randomized algorithm in radio networks computes a maximal one with high probability and with an energy cost of $O(\log^2 n)$ per node~\cite{DGHP21}. In 2026, Ghaffari and Yeoh~\cite{GY26} found a matching that is almost as large as possible with only $O(\log\log n)$ wake-ups per node, and they ask whether $\mathrm{poly}(\log\log n)$ wake-ups and $\mathrm{poly}(\log n)$ rounds are also enough for a maximal one. There are also lower bounds. If each message has only $O(\log n)$ bits, the nodes need $\Omega(n/\log n)$ wake-ups to compute the exact diameter of the network~\cite{DPR26}.

Also in 2026, Fages, Johnen and Rabie~\cite{FJR26} brought this idea to self-stabilization, where it is especially useful, because the nodes have to check for new faults forever. In their elegant model, a node can read the state of a neighbour even while this neighbour sleeps, so the nodes need no common clock and can recover from any initial configuration. The model also shows clearly how the recovery time, the energy used during recovery and the energy used in a stable network depend on each other. The authors designed the first algorithms for it. They compute a $(\Delta+1)$-colouring and a maximal independent set with $O(\Delta)$ wake-ups per node and a maximal matching with $O(\Delta^2)$, and two general methods adapt many existing self-stabilizing algorithms to the model. We build on this work and ask how many wake-ups are really necessary for a maximal matching.

Self-stabilizing algorithms for maximal matching have been studied for a long time, and with the methods of~\cite{FJR26}, they can also be used in the SLEEPING model. For the algorithm of Manne et al.~\cite{MMPT09}, this leads to at most $2n+1$ wake-ups per node. One can also start with the fast self-stabilizing matching algorithm of Barenboim et al.~\cite{BEG22}, which was designed for synchronous networks, and adapt it to nodes that wake up at different times with the method of Devismes et al.~\cite{DIJM24}. If the nodes know~$\Delta$ and store a history of states for each of their edges, $O(\Delta+\log^*M)$ wake-ups per node are then enough. Our algorithms use a single pointer and do not need to know~$\Delta$. Recent papers on self-stabilizing matching study how fast a network recovers from a given number of faults~\cite{BEIK24} and what is possible with a finite automaton at each port of a node~\cite{BEL26}.

On the side of lower bounds, it is known that deterministic algorithms for maximal matching need $\Omega(\Delta)$ rounds in the LOCAL model if $n\ge\Delta^\Delta$~\cite{BBHORS21}. Do they also need $\Omega(\Delta)$ wake-ups? Fages et al.~\cite{FJR26} call this one of the main open questions in the sleeping model of~\cite{CGP20}. The bound on the number of rounds does not answer it, because information can travel far with few wake-ups. On a long path, for example, each node can wake up twice, first to receive a message from the previous node and then to pass it on to the next one. The last node then learns the identifier of the first one, although no node has woken up more than twice. We show that $\Omega(\Delta)$ wake-ups are necessary in the self-stabilizing model. In the model of~\cite{CGP20}, the question remains open, because if all identifiers are different, our proof may let some nodes start later than others.

Our proof is related to round elimination, which has led to strong lower bounds for maximal matching in the LOCAL model~\cite{BBHORS21,BCDO26,BO20,KS25}. There, one removes one round of an algorithm after another. In our model, each node decides for itself when it wakes up, so we undo single wake-ups instead of whole rounds.

\section{Model}\label{sec:model}

Our graphs are finite, simple and undirected, with $n$ nodes and maximum degree~$\Delta$. We write $N(v)$ for the set of neighbours of a node~$v$. A \textbf{matching} is a set of edges with no shared endpoints. It is \textbf{maximal} if no edge joins two unmatched nodes.

Each node~$v$ has an integer identifier $\mathrm{ID}(v)\in[1,M-1]$. The identifiers are locally different, so a node can tell its neighbours apart. The \textbf{input} of a node consists of~$M$, its own identifier and the identifiers of its neighbours.

We use the self-stabilizing SLEEPING model of Fages, Johnen and Rabie~\cite{FJR26}. In this model, nodes save energy by sleeping most of the time, and self-stabilizing means that the network recovers from every fault on its own. Each node has a memory, and its neighbours can read one part of it, which we call the \textbf{public state} of the node. It also has a private clock, which tells it when to wake up. The clock shows an integer in $[1,L]$, where the algorithm fixes~$L$.

All nodes work in synchronous rounds $1,2,\ldots$, but they do not know the number of the present round. If the clock of a node shows more than~$1$ at the start of a round, the node sleeps. Its memory then stays the same, and its clock goes down by one. If the clock shows~$1$, the node is awake and reads the public states of all its neighbours, even of those that sleep. From these states, its input and its own memory, the algorithm determines the new memory of the node and a number in $[1,L]$, which we call its \textbf{wait}. The node sets its clock to this number, so it wakes up again after exactly as many rounds. Nodes that are awake in the same round all read the states from the start of the round.
\begin{figure}[H]
\centering
\begin{tikzpicture}[x=1.05cm,y=.68cm,font=\small,
 s/.style={circle,draw=black!50,fill=white,inner sep=0pt,minimum size=5mm},
 w/.style={circle,draw=orange!85!black,fill=orange!30,line width=1pt,inner sep=0pt,minimum size=5mm}]
\node[anchor=east] at (.3,.95) {round};
\foreach \t in {1,...,8} \node at (\t,.95) {\t};
\node[anchor=east] at (.3,0) {clock of $u$};
\node[anchor=east] at (.3,-1) {clock of $v$};
\draw[black!30] (1,0) -- (8,0) (1,-1) -- (8,-1);
\foreach \t/\c/\k in {1/4/s,2/3/s,3/2/s,4/1/w,5/4/s,6/3/s,7/2/s,8/1/w} \node[\k] at (\t,0) {\c};
\foreach \t/\c/\k in {1/2/s,2/1/w,3/3/s,4/2/s,5/1/w,6/3/s,7/2/s,8/1/w} \node[\k] at (\t,-1) {\c};
\end{tikzpicture}
\caption{The clocks of two neighbours at the start of each round. A node is awake when its clock shows~$1$.}\label{fig:clock}
\end{figure}
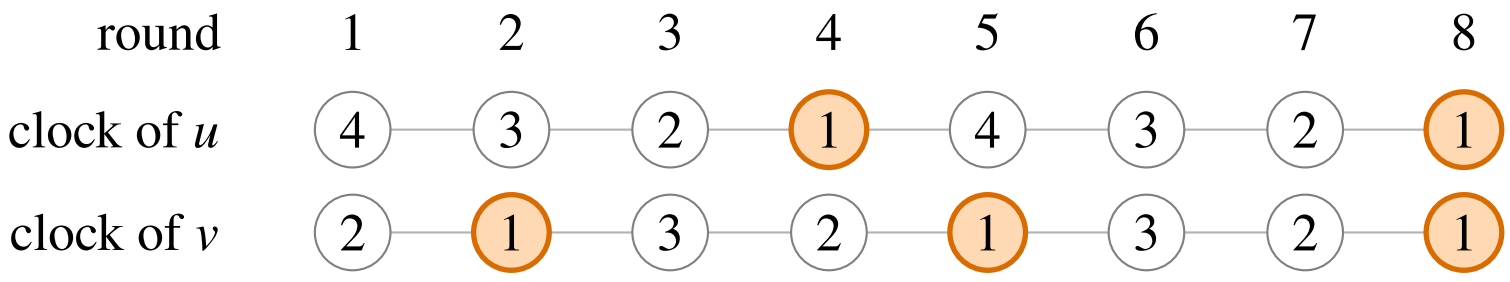
\noindent In Figure~\ref{fig:clock}, for example, node~$v$ wakes up in round~2 and reads the public state of~$u$, although $u$ sleeps in this round. It chooses the wait~3, so it wakes up again in round~5. In round~8, both nodes are awake, and each of them reads the state that the other one had at the start of the round.

A fault can change the memories and the clocks of all nodes, but not their inputs. The memories and the clocks together form a \textbf{configuration} of the network. After a fault, an execution may therefore start from any configuration in which every clock shows a value in $[1,L]$ and every memory is in an allowed state. Which states are allowed depends only on the input of the node, and there is always at least one.

When has the network recovered from a fault? From its input and memory, each node can determine at any time its \textbf{output}, which is either one of its neighbours or `no partner'. The outputs describe a maximal matching if $u$ is the output of~$v$ whenever $v$ is the output of~$u$, and if no edge joins two nodes with the output `no partner'. Each algorithm specifies a set of \textbf{legitimate configurations}, in which the outputs have to describe a maximal matching. The algorithm is \textbf{self-stabilizing} if the network reaches a legitimate configuration from every initial configuration, and if a legitimate configuration always stays legitimate.

The network \textbf{stabilizes} in the first round after which the configuration is legitimate. We measure the time of the recovery by the number of rounds up to this one, and its energy by the number of wake-ups of each node in these rounds. We count all these wake-ups, even if the node itself stops changing earlier. If the initial configuration is already legitimate, there is nothing to count.

\section{The algorithm}\label{sec:rule}

Our algorithm, which we call \Match, works with requests and answers. A node without a partner asks one of its neighbours and goes back to sleep, and when it wakes up again, it should already find an answer. To make this precise, we first describe what the nodes store and how they send requests and form pairs. Then we give the four rules, follow them on a small example and define when the repair is finished.

For these requests and answers, each node stores a status and a pointer, which its neighbours can read as its public state. The status shows the present role of the node. It is either a \textbf{candidate}, which waits for requests from its neighbours, or a \textbf{seeking} node, which looks for a candidate, or a \textbf{taken} node, which has already found a partner. While the status shows the role, the pointer names the neighbour that the node asks or has as its partner. It is an integer in $[0,M-1]$, and we say that a node~$v$ \textbf{points at} $u\in N(v)$ if this integer is $\mathrm{ID}(u)$. If it is not the identifier of a neighbour, for example if it is~$0$, then $v$ points at nobody. Since the memory of a node contains only the status and the pointer, a fault can give both of them any of these values. When we say that a node is taken, we therefore mean only its status, because after a fault, a taken node may have no partner.

When a node asks a candidate and goes back to sleep, the candidate has to wake up first, because otherwise the node would not find an answer. For this reason, candidates sleep for a shorter time than all other nodes. More precisely, for a parameter $L\ge M$, the wait of a candidate~$v$ is $L-M+\mathrm{ID}(v)$, which is less than~$L$, while the wait of every other node is~$L$. A node knows the identifiers of its neighbours and reads their statuses when it wakes up, so it can compute their waits. It does not know, however, how much of this time is left, because the clocks are private. The waits also decide who can ask whom.
\begin{definition}\label{def:request}
A node $v$ \textbf{sends a request} to $u\in N(v)$ if $v$ points at~$u$ and $u$ has a shorter wait than~$v$.
\end{definition}
\noindent Since all other nodes have the longest wait~$L$, only candidates get requests. If two candidates are neighbours, only the one with the larger identifier can send a request to the other one, because it has the longer wait. The sender may go to sleep after that, but its request can still be read as long as the two conditions of the definition hold.

When the candidate wakes up and reads the request, it can accept it by pointing back at the sender and becoming taken. The two nodes then point at each other and form a pair. In general, two neighbours that point at each other form a \textbf{pair} if at least one of them is taken, and then each of them is the \textbf{partner} of the other. One taken node is enough, because the sender may still be asleep and find out only later that its request has been accepted. If neither of them is taken, however, they are not a pair yet. Since a node points at no more than one neighbour, the pairs form a matching. Even in a pair, a taken node can still send a request to its partner by Definition~\ref{def:request}, but this has no effect, because a node with a partner always applies Rule~1 below.

It remains to say what a node does when it wakes up. An awake node~$v$ reads the public states of its neighbours and then applies the first of the following rules that fits. If this rule allows several neighbours, $v$ takes the one with the smallest identifier.
\begin{enumerate}[label=\textbf{Rule \arabic*.},ref=\arabic*,leftmargin=4.2em,labelwidth=3.6em,align=left]
\item If $v$ has a partner, it keeps its pointer and is taken from now on.
\item If $v$ gets requests, it points at one of the senders and becomes taken.
\item If some neighbours have a shorter wait than~$v$, it points at one of them. If $v$ is not a candidate, it becomes seeking.
\item If $v$ is not a candidate, it becomes one. If it has seeking neighbours, it points at one of them, and otherwise it keeps its pointer.
\end{enumerate}
If no rule fits, which is only possible for a candidate, then $v$ keeps its pointer and its status. In all cases, it finally sets its clock to the wait for its new status.

The first two rules form pairs and keep them. By Rule~2, a candidate accepts a request. It then forms a pair with the sender, unless the sender turns to another node in the same round, which can happen right after a fault. When the sender wakes up, it finds its new partner and becomes taken by Rule~1, and from then on, the same rule keeps the two nodes together.

The other two rules are for a node that has neither a partner nor a request, so it has to look for a partner itself. By Rule~3, it asks a neighbour with a shorter wait, which should wake up first and answer in time. If the node is not a candidate, it can ask any neighbour that is one, and it becomes seeking. A candidate can only ask another candidate with a smaller identifier, and it keeps its status, so that its other neighbours can still ask it. What happens if a node finds nobody to ask? By Rule~4, it then becomes a candidate, unless it already is one, and waits for requests.

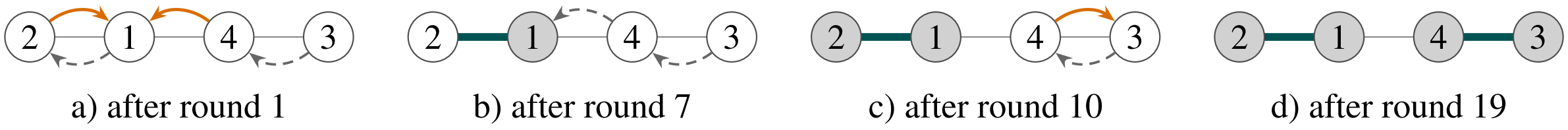
\begin{figure}[H]
\centering
\begin{tikzpicture}[x=1cm,y=1cm,font=\small,>={Stealth[length=1.7mm]},
 c/.style={circle,draw=black!70,fill=white,inner sep=0pt,minimum size=5mm},
 d/.style={c,fill=black!18},
 r/.style={->,orange!85!black,line width=.9pt},
 q/.style={->,black!60,densely dashed,line width=.7pt},
 p/.style={teal!65!black,line width=2.2pt}]
\foreach \k/\x in {a/0,b/4.05,c/8.1,d/12.15} \foreach \i in {0,1,2} \draw[black!45] (\x+\i,0) -- (\x+\i+1,0);
\foreach \x/\i in {4.05/0,8.1/0,12.15/0,12.15/2} \draw[p] (\x+\i,0) -- (\x+\i+1,0);
\foreach \k/\x/\sa/\sb/\sc/\sd in {a/0/c/c/c/c,b/4.05/c/d/c/c,c/8.1/d/d/c/c,d/12.15/d/d/d/d}{
 \node[\sa] (\k2) at (\x,0) {2};
 \node[\sb] (\k1) at (\x+1,0) {1};
 \node[\sc] (\k4) at (\x+2,0) {4};
 \node[\sd] (\k3) at (\x+3,0) {3};
}
\draw[r] (a2) to[bend left=38] (a1);
\draw[r] (a4) to[bend right=38] (a1);
\draw[r] (c4) to[bend left=38] (c3);
\draw[q] (a1) to[bend left=38] (a2);
\draw[q] (b4) to[bend right=38] (b1);
\foreach \k in {a,b,c} \draw[q] (\k3) to[bend left=38] (\k4);
\foreach \x/\t in {0/{a) after round 1},4.05/{b) after round 7},8.1/{c) after round 10},12.15/{d) after round 19}} \node at (\x+1.5,-.72) {\t};
\end{tikzpicture}
\caption{\Match{} on a path. Grey nodes are taken, and thick lines are pairs. For nodes without a partner, solid arrows are requests, and dashed arrows are all other pointers.}\label{fig:example}
\end{figure}

One part of Rule~4 still needs an explanation. Why does a new candidate also point at a seeking neighbour, although it waits for requests itself? This pointer can save a wake-up if the neighbour becomes a candidate in the same round. In Figure~\ref{fig:example}, this happens in round~1 with the neighbours 1 and~2. Node~2 then has the longer wait and should ask node~1. Since it already points at node~1, its request is sent at once, whereas without the pointer, it would have to wake up once more to send it. We follow the whole example below, because it also shows how all four rules work together.

\noindent In Figure~\ref{fig:example}, we run \Match{} on a path with the identifiers $2,1,4,3$, for $M=5$ and $L=10$, so a candidate with identifier~$i$ waits $5+i$ rounds and every other node waits 10 rounds. At the beginning, all nodes are seeking with pointer~$0$ and clock~$1$. In round~1, they therefore all wake up. No node has a partner, a request or a neighbour with a shorter wait, so only Rule~4 fits. By this rule, each node becomes a candidate and points at its seeking neighbour with the smallest identifier. Node~1, for example, has the seeking neighbours 2 and~4, so it points at node~2. In the same way, nodes 2 and~4 point at node~1, and node~3 points at node~4. Only the pointers of nodes 2 and~4 are requests, because the other two lead to a neighbour with a longer wait. Although nodes 1 and~2 now point at each other, they are not a pair yet, because neither of them is taken. This changes in round~7, when node~1 wakes up first and accepts the request of node~2 by Rule~2. The request of node~4, however, is not accepted. When this node wakes up in round~10, it sees that node~1 is taken, so it sends a request to node~3 by Rule~3. Node~3 was awake just before, in round~9, when no rule fitted, so it reads this request only in round~17. It then accepts the request, and the two nodes form a pair. Node~4 finds this out in round~19 and becomes taken by Rule~1. From then on, only the clocks change.

When is the repair finished? This depends on the outputs of the nodes. In algorithm \Match, only a taken node can have a neighbour as its output, namely the one at which it points. In all other cases, the output is `no partner'. We look at nodes 1 and~2 in Figure~\ref{fig:example}b), which are already a pair. Node~1 is taken and points at node~2, so its output is node~2. Node~2, however, is still asleep and a candidate, so its output is `no partner'. The two outputs agree only after round~8, when node~2 has woken up and is taken as well.

The repair of a pair is therefore finished when both of its nodes are taken. For a node without a partner, it is finished when the node is a candidate and has nobody to ask, because then it only waits for requests. In the next definition, we combine these two cases.
\begin{definition}\label{def:settled}
A node is \textbf{done} if it is taken and has a partner. A node~$v$ is \textbf{settled} if one of the following two conditions holds.
\begin{enumerate}[label=(\alph*),nosep]
\item Node $v$ is \emph{done}.
\item Node $v$ is a candidate and has no partner, and no neighbour of~$v$ has a shorter wait than~$v$.
\end{enumerate}
A configuration is \textbf{legitimate} if all nodes are \emph{settled}.
\end{definition}
\begin{fact}\label{fact:legit}
In every legitimate configuration of algorithm \Match, the outputs describe a maximal matching. Once the network has reached such a configuration, only the clocks change.
\end{fact}
\begin{proof}
By Definition~\ref{def:settled}, exactly the taken nodes have partners, so the outputs describe the pairs, which form a matching. We show by contradiction that it is maximal. Suppose that it is not. Then there are two adjacent nodes without partners. Both of them satisfy~(b), so they are candidates, and the one with the smaller identifier has the shorter wait. This contradicts~(b) for the other one.

It remains to show that only clocks change. Let a node~$v$ wake up in this configuration. If $v$ satisfies~(a), then Rule~1 changes nothing. Otherwise, $v$ satisfies~(b), so it is a candidate without a partner. Since the matching is maximal, all neighbours of~$v$ have partners and point at them, so $v$ gets no request. By~(b), no neighbour has a shorter wait either. Hence no rule fits~$v$, and its state does not change.
\end{proof}
\noindent A self-stabilizing algorithm with this last property, namely that only clocks change at the end, is called \textbf{silent}.

\section{Analysis of the algorithm}\label{sec:upper}

In this section we prove Theorem~\ref{thm:upper}. We show that \Match{} always repairs the matching, and that each node wakes up at most $2\Delta+4$ times until then, or only $\Delta+3$ times if we allow more rounds. First, we show that every request is answered before its sender wakes up again. From this, we conclude that after round~$L$, a node turns to a new neighbour at each wake-up until it is \emph{settled}. Since it has at most $\Delta$ neighbours, this bounds the number of rounds until all nodes are \emph{settled}, and we then count all wake-ups in these rounds.

We look mostly at the time after round~$L$. Right after a fault, the clocks can show any values from $1$ to~$L$, but by the end of round~$L$, every node has woken up at least once and has set its clock to its wait.

\subsection{Every request is answered in time}\label{subsec:requests}
A request is \textbf{answered} when the node that gets it is \emph{done}, either with the sender or with another partner. We show that from the end of round~$L$ on, every request is answered before its sender wakes up again. In Figure~\ref{fig:example}, for example, node~4 asks node~3 in round~10. Node~3 accepts this request in round~17, while node~4 wakes up only in round~19. To prove that this is not a coincidence, we start with two simple properties of pairs and candidates.
\begin{lemma}\label{lem:basic}
In every execution of algorithm \Match, the following two properties hold.
\begin{enumerate}[label=(\alph*),nosep]
\item A pair lasts forever, and a node that is \emph{done} stays \emph{done} forever.
\item If a node~$v$ is a candidate at the start of a round, then no neighbour of~$v$ becomes a candidate in this round, so no neighbour gets a shorter wait.
\end{enumerate}
\end{lemma}
\begin{proof}
Part~(a) follows from Rule~1, by which both nodes of a pair keep their pointers, and a taken node with a partner stays taken.

For~(b), suppose that $u\in N(v)$ is not a candidate and wakes up in this round. Since $v$ is a candidate, its wait is less than~$L$, while the wait of~$u$ is~$L$. Node~$u$ thus has a neighbour with a shorter wait, so Rule~3 fits if Rules 1 and~2 do not. Hence $u$ applies one of the first three rules, and none of them makes it a candidate. Since a wait can only become shorter when a node becomes a candidate, no neighbour gets a shorter wait.
\end{proof}

\begin{figure}[H]
\centering
\begin{tikzpicture}[x=1cm,y=.92cm,font=\small,>={Stealth[length=1.7mm]}]
\begin{scope}[yshift=2.4cm]
\draw[black!45] (-1.3,1) -- (11.6,1) (-1.3,0) -- (11.6,0);
\node[anchor=east] at (-1.45,1) {$v$};
\node[anchor=east] at (-1.45,0) {$u$};
\node[anchor=east] at (-2.05,.5) {a)};
\draw[orange!85!black,line width=1.6pt] (.4,1) -- (7,1);
\draw[teal!65!black,line width=1.6pt] (-.9,0) -- (4.2,0);
\draw[black!70,line width=1.6pt] (4.2,0) -- (11.2,0);
\foreach \x/\y in {.4/1,7/1,-.9/0,4.2/0,11.2/0} \fill (\x,\y) circle[radius=2.2pt];
\node[above] at (.4,1.05) {round $t_v$};
\node[below] at (-.9,-.05) {round $t_u$};
\node[above] at (7,1.02) {next wake-up of $v$};
\node[above] at (3.4,1.02) {wait of $v$};
\node[below] at (1.9,-.02) {shorter wait of $u$};
\node[below] at (7.7,-.02) {$u$ is taken and waits $L$ rounds};
\draw[->,orange!85!black,line width=.9pt] (.4,.9) -- (.4,.12);
\draw[->,teal!65!black,line width=.9pt] (4.2,.1) -- (4.2,.88);
\node[right,align=left] at (.45,.5) {request};
\node[right,align=left] at (4.25,.5) {answer};
\end{scope}
\draw[black!45] (-1.3,1) -- (11.6,1) (-1.3,0) -- (11.6,0);
\node[anchor=east] at (-1.45,1) {$v$};
\node[anchor=east] at (-1.45,0) {$u$};
\node[anchor=east] at (-2.05,.5) {b)};
\draw[orange!85!black,line width=1.6pt] (2.6,1) -- (8.4,1);
\draw[black!70,line width=1.6pt] (-.9,0) -- (6.4,0);
\draw[teal!65!black,line width=1.6pt] (6.4,0) -- (10.9,0);
\foreach \x/\y in {2.6/1,8.4/1,-.9/0,6.4/0,10.9/0} \fill (\x,\y) circle[radius=2.2pt];
\node[above] at (2.6,1.05) {round $t_v$};
\node[below] at (-.9,-.05) {round $t_u-L$};
\node[below] at (6.4,-.05) {round $t_u$};
\node[below] at (2.9,-.02) {$u$ is not a candidate};
\node[below] at (9.05,-.02) {$u$ is a candidate};
\node[above] at (5.5,1.02) {$v$ sleeps};
\draw[->,black!70,line width=.9pt] (2.6,.12) -- (2.6,.88);
\node[right,align=left] at (2.65,.5) {$v$ sees that $u$ is not a candidate};
\end{tikzpicture}
\caption{The two cases in the proof of Lemma~\ref{lem:order}. Dots are wake-ups. a) Node~$u$ answers before $v$ wakes up again. b) This case is impossible, because $v$ has seen the old state of~$u$.}\label{fig:order}
\end{figure}
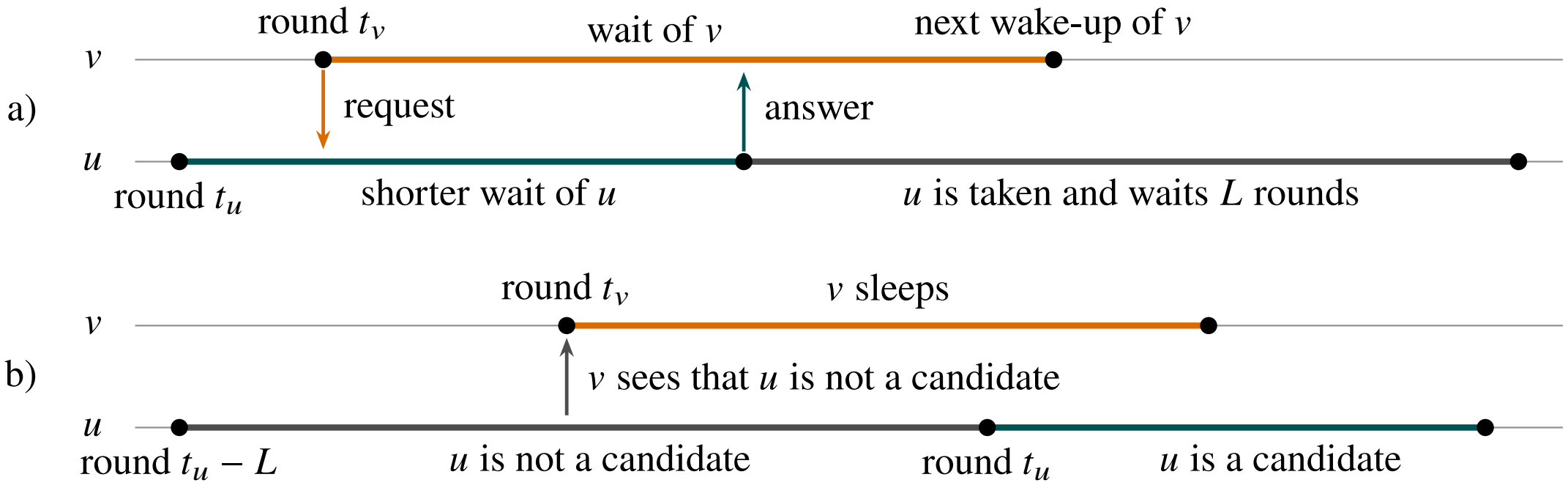

\noindent A candidate has a shorter wait than the nodes that ask it, but does it also wake up before them? This could fail if a node~$u$ becomes a candidate while its neighbour~$v$ is already asleep and points at it, because then $u$ starts its wait later than~$v$. By the next lemma, this does not happen after round~$L$.
\begin{lemma}\label{lem:order}
If a node~$v$ sends a request to~$u$ at the end of a round $t\ge L$, then $u$ wakes up before $v$ does.
\end{lemma}
\begin{proof}
We compare the last wake-ups of the two nodes up to round~$t$. First, we show that the claim follows from the shorter wait of~$u$ if $u$ was not awake later than~$v$. Then we show that the other case is impossible, because of what $v$ saw at its last wake-up.

By the end of round~$L$, both nodes have woken up at least once. Let $t_v\le t$ be the last round in which $v$ was awake, and let $t_u\le t$ be the last round in which $u$ was awake. Since round~$t_v$, node~$v$ has slept and pointed at~$u$.

We begin with the first case, $t_u\le t_v$ (see Figure~\ref{fig:order}a). At the end of round~$t_v$, the clock of~$v$ showed the whole wait of~$v$, while the clock of~$u$ showed at most the wait of~$u$. Since $u$ has the shorter wait, it wakes up before~$v$.

We now turn to the second case, $t_u>t_v$, and show by contradiction that it is impossible. For this, we first find out when $u$ became a candidate. Since $u$ gets a request at the end of round~$t$, it has been a candidate since the end of round~$t_u$. If it had been a candidate before this round, it would have found the request of~$v$, applied Rule 1 or~2 and become taken. Hence $u$ became a candidate in round~$t_u$ by Rule~4. Before that, its wait was~$L$, so its previous wake-up, if there was one, was in round~$t_u-L$.

What did $v$ see in round~$t_v$? Node~$v$ still slept in round~$t_u$, and its wait is at most~$L$, so round~$t_v$ came after round~$t_u-L$. In round~$t_v$, $v$ therefore saw that $u$ was not a candidate (see Figure~\ref{fig:order}b), and still it has pointed at~$u$ since then. Each rule that $v$ can have applied in this round leads to a contradiction. We consider all three possibilities:
\begin{itemize}[nosep]
\item Rule~3 is not possible, because it chooses a candidate.
\item After Rule~4 or no rule, $v$ is a candidate until it wakes up again. By Lemma~\ref{lem:basic}(b), $u$ then does not become a candidate in round~$t_u$.
\item After Rule 1 or~2, $v$ is taken. Moreover, $u$ slept in this round and already pointed at~$v$, because it was the partner of~$v$ or sent it a request. The two nodes have thus been a pair since round~$t_v$, so $u$ applies Rule~1 in round~$t_u$ and does not become a candidate.\qedhere
\end{itemize}
\end{proof}

\noindent The candidate therefore wakes up before the sender of the request. In the next lemma, we show that it is then \emph{done}, so the request is answered.
\begin{lemma}\label{lem:done}
Let $t>L$.
\begin{enumerate}[label=(\alph*),nosep]
\item If a node applies Rule 1 or~2 in round~$t$, then it is \emph{done} at the end of this round.
\item If a node~$v$ chooses~$u$ by Rule~3 in round~$t$ or sends a request to~$u$ at the end of this round, then $u$ is \emph{done} when $v$ wakes up next.
\item From the end of round~$2L$ on, every taken node is \emph{done}.
\end{enumerate}
\end{lemma}
\begin{proof}
We begin with~(a). If a node~$v$ applies Rule~1 in round~$t$, then it already has a partner, and by this rule, it is taken from now on. Since a pair lasts forever by Lemma~\ref{lem:basic}(a), $v$ still has this partner at the end of the round, so it is \emph{done}. Suppose now that $v$ accepts a request of~$u$ by Rule~2. This request was already there at the end of round $t-1\ge L$, so by Lemma~\ref{lem:order}, $u$ wakes up only after~$v$. It therefore sleeps in round~$t$ and still points at~$v$ at its end. Hence $v$ is taken and has the partner~$u$.

We now prove~(b). A node that is \emph{done} stays \emph{done} by Lemma~\ref{lem:basic}(a), so it is enough that $u$ is \emph{done} at some time before $v$ wakes up next. If $v$ sends a request to~$u$ at the end of round~$t$, then $u$ wakes up before~$v$ by Lemma~\ref{lem:order}. It gets this request, applies Rule 1 or~2 and is \emph{done} by~(a). Otherwise, $v$ has chosen~$u$ by Rule~3 but sends it no request at the end of the round. Rule~3 chooses only a neighbour with a shorter wait and does not make the wait of~$v$ shorter, so the wait of~$u$ must have become longer. Hence $u$ has stopped being a candidate in this round. It did so by Rule 1 or~2, so $u$ is \emph{done} by~(a).

It remains to prove~(c). Every node is awake at least once in any $L$ consecutive rounds. From the end of round~$2L$ on, the last wake-up of every node was therefore after round~$L$. A taken node applied Rule 1 or~2 at this wake-up, so it is \emph{done} by~(a).
\end{proof}

\subsection{Counting the wake-ups}\label{subsec:counting}
We now bound the time until all nodes are \emph{settled}. First, we show that after round~$L$, a \emph{settled} node stays \emph{settled} forever. Then we show that until a node is \emph{settled}, it points at a new neighbour after each wake-up, so at most $\Delta+1$ wake-ups are enough. From this, we obtain the number of rounds and of all wake-ups.
\begin{lemma}\label{lem:settled}
A node that is \emph{settled} at the end of a round $t\ge L$ stays \emph{settled} forever.
\end{lemma}
\begin{proof}
Let $v$ be a node that is \emph{settled} at the end of round~$t$. By Definition~\ref{def:settled}, this means that $v$ is \emph{done}, or that $v$ is a candidate without a partner and no neighbour has a shorter wait. In the first case, $v$ stays \emph{done} forever by Lemma~\ref{lem:basic}(a).

In the second case, no neighbour gets a shorter wait as long as $v$ is a candidate, by Lemma~\ref{lem:basic}(b). A candidate needs such a neighbour to send a request or to apply Rule~3, so during this time, $v$ does neither. It also gets no partner when a neighbour wakes up, because this neighbour would have to accept a request of~$v$. Hence nothing changes until $v$ accepts a request by Rule~2. Then it is \emph{done} by Lemma~\ref{lem:done}(a), and we are in the first case.
\end{proof}
\noindent We call a wake-up of a node after round~$L$ an \textbf{attempt} if the node is still not \emph{settled} afterwards. We show that with each attempt, the node turns to a new neighbour. It can send a request to this neighbour, but by Rule~4, it may also only point at a seeking neighbour or keep an old pointer.
\begin{lemma}\label{lem:different}
After each attempt, a node points at a different neighbour than after all its earlier attempts since the end of round~$L$. Every node therefore makes at most $\Delta$ attempts.
\end{lemma}
\begin{proof}
We show in three steps that in an attempt, a node applies Rule 3 or~4, that it then points at a neighbour, and that it does not choose this neighbour in any later attempt.

Let $v$ make an attempt in round~$t$. After Rule 1 or~2, it would be \emph{settled} by Lemma~\ref{lem:done}(a). If no rule fitted, then $v$ would be a candidate before this round, because Rule~4 fits every other node. By Rules 1 and~3, it would also have no partner and no neighbour with a shorter wait. It would thus already be \emph{settled} and stay so by Lemma~\ref{lem:settled}. Hence $v$ applies Rule 3 or~4.

Next, we show that $v$ points at a neighbour after this attempt. This is clear if $v$ chooses a neighbour in round~$t$. Otherwise, $v$ applies Rule~4 and keeps its pointer. Since $t>L$, it has woken up before, and it was not a candidate after its previous wake-up, because otherwise Rule~4 would not fit now. At that wake-up, it therefore applied one of the first three rules, and it has pointed at a neighbour since then.

It remains to show that this neighbour is a new one after each attempt. For this, we first show by contradiction that $v$ chooses a neighbour in every later attempt. Suppose that $v$ makes another attempt in a round $r>t$ but does not choose a neighbour. We show that $v$ would then be \emph{settled} after this round.

We first look at the neighbours of~$v$. Since $v$ chooses none of them, it applies Rule~4 and has no seeking neighbour. No neighbour is a candidate either, because $v$ would choose it by Rule~3. Hence all neighbours are taken. Node~$v$ was not a candidate before round~$r$, so it has slept for $L$ rounds, and its previous wake-up was in round $r-L\ge t>L$. We are thus after round~$2L$, and by Lemma~\ref{lem:done}(c), all neighbours are \emph{done}. They stay taken, and none of them is the partner of~$v$, because Rule~1 did not fit~$v$.

Now we look at~$v$ itself. By Rule~4, it becomes a candidate. It has no partner, and no neighbour has a shorter wait, because taken nodes have the longest wait. By Definition~\ref{def:settled}, $v$ is therefore \emph{settled} after round~$r$. This contradicts the assumption that $v$ makes an attempt in this round. Hence $v$ chooses a neighbour in every later attempt.

Now let $x$ be the neighbour at which $v$ points after round~$t$. We show that $v$ does not choose~$x$ in any later attempt. In round~$t$, $v$ applies Rule~3 or~4. We can use Lemma~\ref{lem:done}(b) unless $v$ applies Rule~4 and sends no request to~$x$, so we consider two cases.
\begin{itemize}[nosep]
\item Suppose that $v$ applies Rule~3 in round~$t$ or sends a request to~$x$ at its end. By Lemma~\ref{lem:done}(b), $x$ is \emph{done} when $v$ wakes up next, and it stays \emph{done}, but by Rules 3 and~4, $v$ chooses only candidates and seeking nodes.
\item Suppose that $v$ applies Rule~4 in round~$t$ and sends no request to~$x$. Then $v$ is a candidate that points at~$x$, so by Definition~\ref{def:request}, $x$ does not have a shorter wait than~$v$. By Lemma~\ref{lem:basic}(b), this does not change as long as $v$ is a candidate. It stops being a candidate only by Rule 1 or~2, and then it is \emph{done} and makes no more attempts. In all later attempts, $v$ is therefore still a candidate and applies Rule~3, which chooses only neighbours with a shorter wait and thus not~$x$.\qedhere
\end{itemize}
\end{proof}

\noindent A \emph{settled} node still wakes up until the whole network is stable, so we now count these wake-ups as well.
\begin{theorem}\label{thm:general}
For every integer $L\ge M$, \Match{} is a deterministic silent self-stabilizing algorithm for maximal matching. It stabilizes within $(\Delta+2)L$ rounds, and in these rounds each node wakes up at most $\lceil(\Delta+2)L/(L-M+1)\rceil$ times.
\end{theorem}
\begin{proof}
By Lemma~\ref{lem:different}, a node is \emph{settled} after one of its first $\Delta+1$ wake-ups after round~$L$. The first of them comes by round~$2L$, and each of the others at most $L$ rounds after the previous one. By Lemma~\ref{lem:settled}, all nodes are thus \emph{settled} after $2L+\Delta L=(\Delta+2)L$ rounds. By Fact~\ref{fact:legit}, \Match{} is self-stabilizing and silent.

It remains to count the wake-ups. Recall from Section~\ref{sec:rule} that a candidate~$v$ waits $L-M+\mathrm{ID}(v)$ rounds and that every other node waits $L$~rounds. The shortest possible wait is thus $L-M+1$, for a candidate with identifier~$1$. In $(\Delta+2)L$ rounds, a node therefore wakes up at most $\lceil(\Delta+2)L/(L-M+1)\rceil$ times.
\end{proof}
\par\medskip\noindent\textbf{Theorem~\ref{thm:upper}.} \emph{There are two deterministic self-stabilizing algorithms for maximal matching such that} \begin{enumerate}[label=\emph{(\alph*)},nosep] \item \emph{the first algorithm stabilizes within $2\Delta+4$ wake-ups per node and $2M(\Delta+2)$ rounds,} \item \emph{the second algorithm stabilizes within $\Delta+3$ wake-ups per node and $M^2(\Delta+2)$ rounds.} \end{enumerate}\par
\begin{proof}
We use Theorem~\ref{thm:general} twice. For~(a), let $L=2M$, so \Match{} stabilizes within $2M(\Delta+2)$ rounds. Since $L/(L-M+1)=2M/(M+1)<2$, each node wakes up at most $2(\Delta+2)=2\Delta+4$ times.

For~(b), let $L=M^2$, so \Match{} stabilizes within $M^2(\Delta+2)$ rounds. To show that each node wakes up at most $\Delta+3$ times, we need $(\Delta+2)L\le(\Delta+3)(L-M+1)$ in Theorem~\ref{thm:general}. If we subtract $(\Delta+2)L$ on both sides, this becomes $(\Delta+3)(M-1)\le L$. A node of degree~$\Delta$ and its neighbours have $\Delta+1$ different identifiers, and there are only $M-1$ identifiers. Hence $\Delta+1\le M-1$, which means that $\Delta+3\le M+1$. We obtain $(\Delta+3)(M-1)\le(M+1)(M-1)=M^2-1<L$, as needed.
\end{proof}
\noindent With other values of~$L$, we can trade time for energy. By Theorem~\ref{thm:general}, for every $\varepsilon\in(0,1]$, at most $\lceil(1+\varepsilon)(\Delta+2)\rceil$ wake-ups per node and $O(\Delta M/\varepsilon)$ rounds are enough if $L=\lceil M(1+1/\varepsilon)\rceil$. For $\varepsilon=1/\log_2M$, all waits are $\Theta(M\log M)$ as in the algorithm of Fages et al.~\cite{FJR26}, and we obtain the second row of Table~\ref{tab:results}. If the nodes know~$\Delta$, then $\varepsilon=1/(\Delta+2)$ gives $\Delta+3$ wake-ups in $O(\Delta^2M)$ rounds.

\section{The lower bound}\label{sec:lower}

In this section we prove Theorem~\ref{thm:lower}. We fix $\Delta\ge2$, $M>4\Delta$ and a deterministic self-stabilizing algorithm that computes a maximal matching on all trees of maximum degree at most~$\Delta$ with locally different identifiers in $[1,M-1]$. We run this algorithm on infinite trees and look at a time before any node of these trees has woken up $\Delta$ times. First, we show that one of the trees then contains two neighbours whose outputs do not fit together. After that, we cut finite parts out of the infinite trees and join them into one finite tree, in which many nodes wake up $\Delta$ times by the time the network stabilizes.

\subsection{Full trees and histories}\label{subsec:histories}

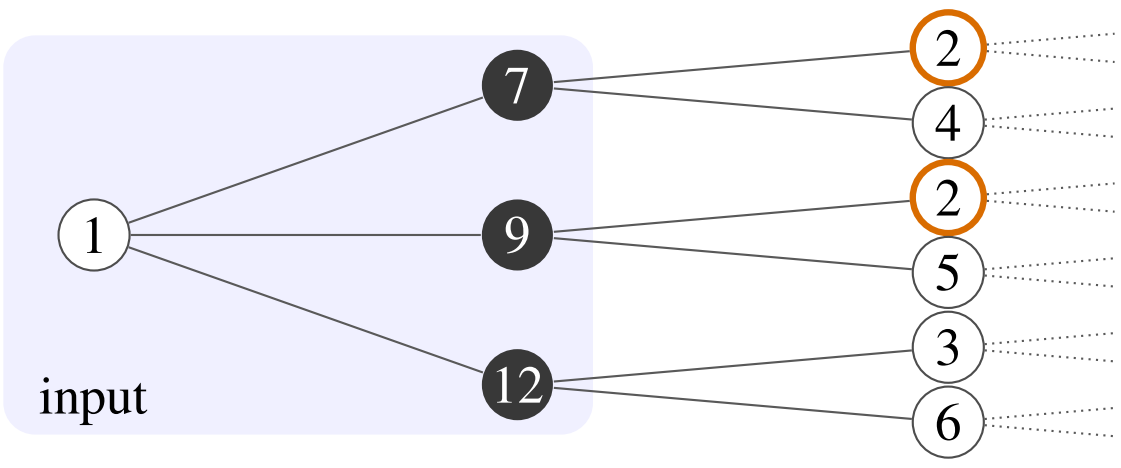
\begin{figure}[H]
\centering
\begin{tikzpicture}[x=1cm,y=.55cm,every node/.style={font=\small},
 wh/.style={circle,draw=black!70,fill=white,inner sep=0pt,minimum size=4.7mm},
 bl/.style={circle,fill=black!78,text=white,inner sep=0pt,minimum size=4.7mm}]
\fill[blue!6,rounded corners=6pt] (-.6,-2.4) rectangle (3.3,2.4);
\node[anchor=west] at (-.5,-2) {input};
\node[wh] (r) at (0,0) {1};
\node[bl] (a) at (2.8,1.8) {7};
\node[bl] (b) at (2.8,0) {9};
\node[bl] (c) at (2.8,-1.8) {12};
\foreach \n in {a,b,c} \draw[black!65] (r) -- (\n);
\node[wh,draw=orange!85!black,line width=1.2pt] (a1) at (5.65,2.25) {2};
\node[wh] (a2) at (5.65,1.35) {4};
\node[wh,draw=orange!85!black,line width=1.2pt] (b1) at (5.65,.45) {2};
\node[wh] (b2) at (5.65,-.45) {5};
\node[wh] (c1) at (5.65,-1.35) {3};
\node[wh] (c2) at (5.65,-2.25) {6};
\foreach \p/\q in {a/a1,a/a2,b/b1,b/b2,c/c1,c/c2} \draw[black!65] (\p) -- (\q);
\foreach \q in {a1,a2,b1,b2,c1,c2} \draw[black!65,densely dotted] (\q) -- ++(1.1,.17) (\q) -- ++(1.1,-.17);
\end{tikzpicture}
\caption{A part of a full tree for $\Delta=3$. The shaded area is the input of node~$1$, and the identifier~$2$ appears twice.}\label{fig:full}
\end{figure}

Our trees use only the identifiers $1,\ldots,4\Delta$, even if there are more. This is enough for an infinite tree, because identifiers only have to be locally different, so each of them may appear many times. We colour $1,\ldots,2\Delta$ white and $2\Delta+1,\ldots,4\Delta$ black. A \textbf{full tree} is an infinite tree in which every node has exactly $\Delta$ neighbours, their identifiers are different, and all of them have the other colour, as in Figure~\ref{fig:full}.

We can build a full tree step by step. When we choose the neighbours of a new node, only one of them is already there, and the others are free. There are thus many different full trees, and a node with the same identifier and the same neighbours appears in many of them. When we speak of one node~$v$ in several full trees, we mean one node with the same identifier in each of them.

We run the algorithm on all full trees. This is possible, because the rules of the algorithm are local, and every node and its neighbours look the same as in some finite tree. All clocks start with the value~$1$. For every input, we choose one allowed memory state in which all nodes with this input start.

What can a node know at a given time? At the beginning, it only knows its input. When it wakes up, it reads the public states of its neighbours, so it cannot learn more than what they know at the start of this round. We collect all this information in the \textbf{history} of the node. We use histories only in the proof, so the algorithm does not store them. At the beginning, the history is the input. When the node wakes up, its new history consists of its old one and those of its neighbours at the start of this round. In Figure~\ref{fig:full}, for example, the first history of node~$1$ is the shaded area. In round~$1$, all nodes wake up, and node~$1$ reads the inputs of $7$, $9$ and~$12$. Its history then describes the whole figure and not only the shaded area.

The algorithm is deterministic, so the history of a node determines its memory, its output, its past wake-ups and the next one. A node cannot distinguish full trees in which it has the same history.

Later, we go back in time, and we do not want two neighbours to wake up at once. We therefore divide each round into $4\Delta$ \textbf{turns}, and we number the turns of all rounds $1,2,3,\ldots$ in order. Turn~$0$ is the beginning. In the $i$-th turn of a round, the awake nodes with the identifier~$i$ get their new histories, and we count their wake-up here. They still read the histories from the start of the round, so nothing else changes.

\subsection{Reserving and warning}\label{subsec:promises}
The outputs of two neighbours $u$ and~$w$ \textbf{do not fit together} if one of them, say~$u$, outputs~$w$ as its partner, but $w$ does not output~$u$, or if both output `no partner'. A maximal matching has no such neighbours. Our goal is now to show that some full tree contains such neighbours as long as no node has woken up $\Delta$ times.

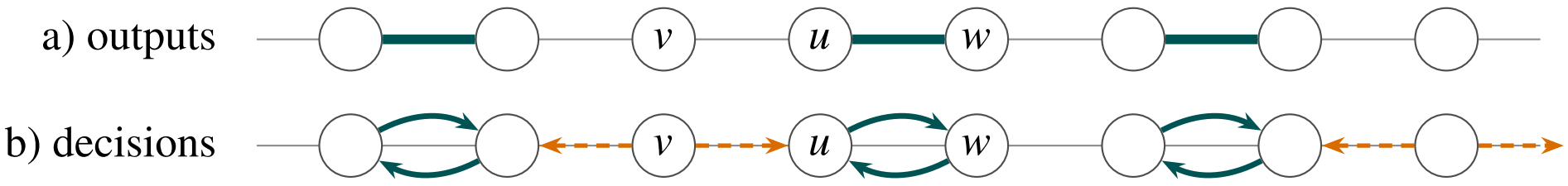
\begin{figure}[H]
\centering
\begin{tikzpicture}[x=1.25cm,y=1cm,font=\small,>={Stealth[length=1.8mm]},
 n/.style={circle,draw=black!70,fill=white,inner sep=0pt,minimum size=5mm},
 re/.style={->,teal!65!black,line width=1.3pt},
 wa/.style={->,orange!85!black,line width=1pt,densely dashed}]
\foreach \y in {0,-.85} {
 \draw[black!45] (-.6,\y) -- (7.6,\y);
 \foreach \i/\l in {0/,1/,2/v,3/u,4/w,5/,6/,7/} \node[n] (n\i) at (\i,\y) {$\l$};
 \ifdim\y pt=0pt
  \foreach \a/\b in {0/1,3/4,5/6} \draw[teal!65!black,line width=2.2pt] (n\a) -- (n\b);
 \else
  \foreach \a/\b in {0/1,3/4,5/6} {\draw[re] (n\a) to[bend left=28] (n\b); \draw[re] (n\b) to[bend left=28] (n\a);}
  \foreach \a/\b in {2/1,2/3,7/6} \draw[wa] (n\a) -- (n\b);
  \draw[wa] (n7) -- (7.75,\y);
 \fi}
\node[anchor=east] at (-.75,0) {a) outputs};
\node[anchor=east] at (-.75,-.85) {b) decisions};
\end{tikzpicture}
\caption{A part of a full tree for $\Delta=2$. Thick lines are pairs, solid arrows reserve, and dashed arrows warn.}\label{fig:plan}
\end{figure}

We will argue by contradiction and assume that all outputs fit together. What does the output of a node~$v$ then mean for its neighbours? If $v$ outputs a neighbour~$u$, then nobody else can have $u$ as its partner. We say that $v$ reserves~$u$. If $v$ outputs `no partner', then each of its neighbours needs a partner other than~$v$. We say that $v$ warns them. Figure~\ref{fig:plan} shows an example. The algorithm does not send these as messages.
Now we go back in time and undo one wake-up after another. Before a wake-up, $v$ does not know what it will read, so its decision must be right in all trees that look the same to~$v$. A neighbour that $v$ warns after the wake-up may reserve~$v$ in another one of these trees, so $v$ must not warn it yet. There is at most one such neighbour, because otherwise two nodes could reserve~$v$ in the same tree. Each wake-up that we undo thus costs at most one warning, and in condition~(i) below, we ask for one more warning than wake-ups. Such decisions would then exist even at the beginning, but we show that they do not.
\begin{definition}\label{def:marks}
A \textbf{decision} of a node~$v$ is either $\textsf{reserve}(u)$ for one neighbour~$u$ of~$v$, or $\textsf{warn}(W)$ for a set~$W$ of neighbours of~$v$. In the first case, $v$ \textbf{reserves}~$u$, and in the second case, $v$ \textbf{warns} all nodes in~$W$.
\end{definition}
\begin{definition}\label{def:plan}
Let $t\ge0$. A \textbf{plan} after turn~$t$ is a function~$P$ that maps every history~$h$ of a node after turn~$t$ to a decision~$P(h)$ of this node. If every node of every full tree makes the decision~$P(h)$ for its history~$h$, then the following three conditions hold for every node~$v$ of every full tree.
\begin{enumerate}[label=(\roman*),nosep]
\item If $v$ has woken up $k$ times and reserves nobody, then it warns at least $k+1$ neighbours.
\item If $v$ reserves a neighbour~$u$, then no other node reserves~$u$.
\item If $v$ warns a neighbour~$u$, then $u$ neither reserves nor warns~$v$.
\end{enumerate}
\end{definition}
\begin{lemma}\label{lem:fit}
Let $s\ge1$ be such that after round~$s$, every node of every full tree has woken up at most $\Delta-1$ times and all outputs fit together. Then there is a plan after the last turn of round~$s$.
\end{lemma}
\begin{proof}
The algorithm is deterministic, so the history~$h$ of a node~$v$ after round~$s$ determines its output. As in Figure~\ref{fig:plan}, we set $P(h)=\textsf{reserve}(u)$ if this output is a neighbour~$u$, and $P(h)=\textsf{warn}(W)$ if it is `no partner', where $W$ is the set of all $\Delta$ neighbours of~$v$. We check the conditions of Definition~\ref{def:plan} for~$v$.
\begin{enumerate}[label=(\roman*),nosep]
\item Let $v$ reserve nobody. Then $v$ warns all its neighbours, and in a full tree, these are $\Delta$ nodes. Since $v$ has woken up $k\le\Delta-1$ times, it warns at least $k+1$ neighbours.
\item Let $v$ reserve~$u$. Then $v$ outputs~$u$. The outputs fit together, so $u$ outputs~$v$. If another node~$w$ also reserved~$u$, then $u$ would output~$w$ too, but a node has only one output.
\item Let $v$ warn~$u$. Then $v$ outputs `no partner'. The outputs fit together, so $u$ outputs a neighbour other than~$v$. Hence $u$ reserves this neighbour, and it neither reserves nor warns~$v$.\qedhere
\end{enumerate}
\end{proof}
It remains to show that there is no plan at the beginning, when the history of a node consists of its identifier~$x$ and the set~$S$ of its neighbours. A plan~$P$ would map each such pair to a decision~$P(x,S)$. We use these decisions to define a directed graph~$G_P$. Its nodes are the identifiers $1,\ldots,4\Delta$. Recall that $2\Delta$ of them are white and $2\Delta$ are black, and that neighbours in a full tree have different colours. There is a \textbf{reserving edge} from~$x$ to~$y$ if $P(x,S)=\textsf{reserve}(y)$ for some set~$S$, and a \textbf{warning edge} from~$x$ to~$y$ if $P(x,S)=\textsf{warn}(W)$ for some sets $S$ and~$W$ with $y\in W$. An edge can be of both kinds.
\begin{fact}\label{fact:arrows}
Let $P$ be a plan at the beginning. Then at least $\Delta+1$ edges leave every node~$x$ of~$G_P$.
\end{fact}
\begin{proof}
By symmetry, let $x$ be white. Its neighbours in a full tree can be any $\Delta$ of the $2\Delta$ black identifiers. By Definition~\ref{def:plan}(i) with $k=0$, $x$ always reserves or warns one of its neighbours, so among any $\Delta$ black identifiers, there is at least one to which an edge leads from~$x$. Hence there are at most $\Delta-1$ black identifiers to which no edge leads from~$x$, and at least $2\Delta-(\Delta-1)=\Delta+1$ to which one does (Figure~\ref{fig:count}a).
\end{proof}
\begin{fact}\label{fact:onereserve}
Let $P$ be a plan at the beginning. Then at most one reserving edge enters every node~$y$ of~$G_P$.
\end{fact}
\begin{proof}
We argue by contradiction. Suppose that there are two such edges, from $x$ and from~$x'$. Then $P(x,S)=P(x',S')=\textsf{reserve}(y)$ for some sets $S$ and~$S'$. In a full tree in which a node~$y$ has the neighbours $x$ and~$x'$, and these have the neighbours $S$ and~$S'$, both reserve~$y$. This contradicts Definition~\ref{def:plan}(ii).
\end{proof}
\begin{lemma}\label{lem:count}
There is no plan at the beginning.
\end{lemma}
\begin{proof}
We argue by contradiction. Suppose that $P$ is such a plan. We build a full tree in which some node~$y$ is warned by all its neighbours. By Fact~\ref{fact:arrows}, $G_P$ has at least $4\Delta(\Delta+1)$ edges. It has only $4\Delta$ nodes, so at least $\Delta+1$ edges enter some node~$y$. By Fact~\ref{fact:onereserve}, at most one of them is reserving, so at least $\Delta$ of them are warning edges (Figure~\ref{fig:count}b). Let $x_1,\ldots,x_\Delta$ be nodes from which they start. For each~$i$, there are then sets $S_i$ and~$W_i$ with $P(x_i,S_i)=\textsf{warn}(W_i)$ and $y\in W_i\subseteq S_i$. Since $y$ is in every~$S_i$, there is a full tree in which a node~$y$ has the neighbours $x_1,\ldots,x_\Delta$ and each~$x_i$ has the neighbours~$S_i$ (Figure~\ref{fig:count}c). In this tree, every~$x_i$ warns~$y$, so by Definition~\ref{def:plan}(iii), $y$ neither reserves nor warns~$x_i$. Hence $y$ reserves and warns nobody, which contradicts Definition~\ref{def:plan}(i) with $k=0$.
\end{proof}
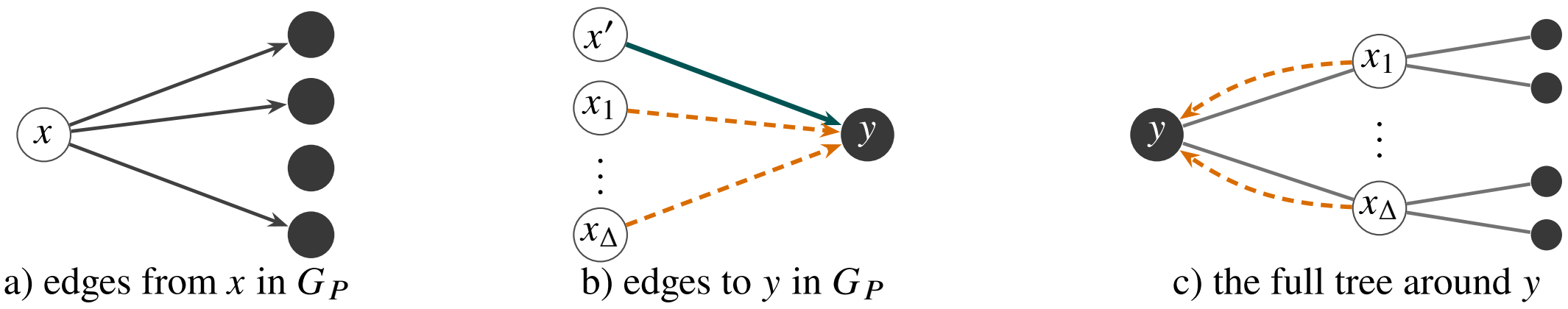
\begin{figure}[H]
\centering
\begin{tikzpicture}[x=1cm,y=.6cm,font=\small,>={Stealth[length=1.8mm]},
 wh/.style={circle,draw=black!70,fill=white,inner sep=0pt,minimum size=4.8mm},
 bl/.style={circle,fill=black!78,text=white,inner sep=0pt,minimum size=4.8mm},
 ed/.style={->,black!75,line width=.9pt},
 re/.style={->,teal!65!black,line width=1.3pt},
 wa/.style={->,orange!85!black,line width=1.1pt,densely dashed}]
\begin{scope}
 \node[wh] (x) at (0,0) {$x$};
 \foreach \i/\y in {1/1.5,2/.5,3/-.5,4/-1.5} \node[bl,minimum size=4.2mm] (y\i) at (2.4,\y) {};
 \foreach \i in {1,2,4} \draw[ed] (x) -- (y\i);
 \node at (1.2,-2.25) {a) edges from~$x$ in~$G_P$};
\end{scope}
\begin{scope}[xshift=5cm]
 \node[wh] (p) at (0,1.5) {$x'$};
 \node[wh] (q) at (0,.4) {$x_1$};
 \node at (0,-.45) {$\vdots$};
 \node[wh] (s) at (0,-1.5) {$x_\Delta$};
 \node[bl] (y) at (2.4,0) {$y$};
 \draw[re] (p) -- (y);
 \draw[wa] (q) -- (y);
 \draw[wa] (s) -- (y);
 \node at (1.2,-2.25) {b) edges to~$y$ in~$G_P$};
\end{scope}
\begin{scope}[xshift=10cm]
 \node[bl] (y) at (0,0) {$y$};
 \node at (2,.1) {$\vdots$};
 \foreach \i/\l/\y/\b in {1/1/1.1/16,2/\Delta/-1.1/-16} {
  \node[wh] (x\i) at (2,\y) {$x_\l$};
  \draw[black!55,line width=.9pt] (y) -- (x\i);
  \foreach \s in {.4,-.4} {\node[bl,minimum size=2.8mm] (z) at (3.5,\y+\s) {}; \draw[black!55,line width=.9pt] (x\i) -- (z);}
  \draw[wa] (x\i) to[bend right=\b] (y);}
 \node at (1.8,-2.25) {c) the full tree around~$y$};
\end{scope}
\end{tikzpicture}
\caption{The proof of Lemma~\ref{lem:count}, in a) for $\Delta=2$. Solid green arrows reserve, and dashed arrows warn.}\label{fig:count}
\end{figure}

\subsection{Going back by one turn}\label{subsec:undo}
It remains to show that a plan after turn~$t$ leads to a plan after turn~$t-1$. Recall that each round has one turn for each identifier, and that only nodes with this identifier can wake up in this turn. By assumption, nodes within distance two have different identifiers. So if $v$ wakes up in turn~$t$, its neighbours and their other neighbours sleep in this turn, and only $v$ needs a new decision. Before this turn, $v$ does not know in which full tree it is, so its decision must be right in all full trees in which it has the same history.

\begin{figure}[H]
\centering
\begin{tikzpicture}[x=1cm,y=.46cm,font=\small,>={Stealth[length=1.8mm]},
 n/.style={circle,draw=black!70,fill=white,inner sep=0pt,minimum size=4.7mm},
 o/.style={circle,draw=black!55,fill=black!12,inner sep=0pt,minimum size=2.8mm},
 re/.style={->,teal!65!black,line width=1.5pt},
 wa/.style={->,orange!85!black,line width=1pt,densely dashed}]
\foreach \s/\t in {0/{a) in some trees of~$\mathcal T$},5.2/{b) the tree~$T^*$ after the turn},10.4/{c) $P'$ before the turn}} {
 \begin{scope}[xshift=\s cm]
 \node[n] (v) at (0,0) {$v$};
 \foreach \i/\y in {1/1.8,2/.6,3/-.6,4/-1.8} {
  \node[n] (u\i) at (2.1,\y) {$u_\i$};
  \node[o] (x\i) at (3.35,\y) {};
  \draw[black!35] (v) -- (u\i) -- (x\i);
 }
 \node at (1.65,-3.05) {\t};
 \end{scope}}
\begin{scope}
 \node[n] (v) at (0,0) {$v$};
 \foreach \i/\y in {1/1.8,2/.6,3/-.6,4/-1.8} {\node[n] (u\i) at (2.1,\y) {$u_\i$}; \node[o] (x\i) at (3.35,\y) {};}
 \draw[wa] (u1) to[bend right=12] (v);
 \draw[re] (u2) to[bend right=10] (v);
 \foreach \i in {2,3,4} \draw[re] (x\i) -- (u\i);
\end{scope}
\begin{scope}[xshift=5.2cm]
 \node[n] (v) at (0,0) {$v$};
 \foreach \i/\y in {1/1.8,2/.6,3/-.6,4/-1.8} {\node[n] (u\i) at (2.1,\y) {$u_\i$}; \node[o] (x\i) at (3.35,\y) {};}
 \draw[wa] (u1) to[bend right=12] (v);
 \foreach \i in {2,3,4} {\draw[re] (x\i) -- (u\i); \draw[wa] (v) to[bend right=8] (u\i);}
\end{scope}
\begin{scope}[xshift=10.4cm]
 \node[n] (v) at (0,0) {$v$};
 \foreach \i/\y in {1/1.8,2/.6,3/-.6,4/-1.8} {\node[n] (u\i) at (2.1,\y) {$u_\i$}; \node[o] (x\i) at (3.35,\y) {};}
 \foreach \i in {3,4} \draw[wa] (v) to[bend right=8] (u\i);
\end{scope}
\end{tikzpicture}
\caption{Undoing the second wake-up of~$v$ for $\Delta=4$. A solid arrow reserves a node, and a dashed arrow warns it.}\label{fig:undo}
\end{figure}
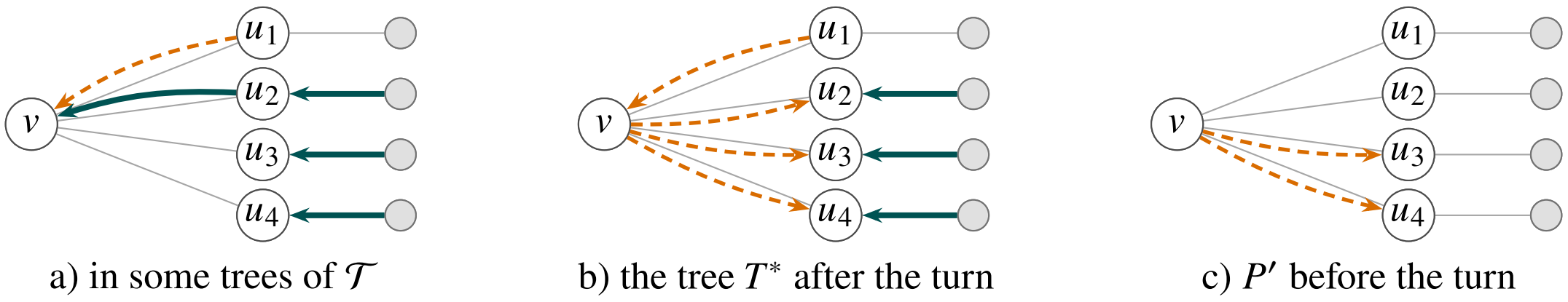

We first show that we can exchange parts of such trees. If we remove~$v$ from a full tree, the part that contains a neighbour~$u$ of~$v$ is the \textbf{branch} of~$u$ (Figure~\ref{fig:join}).
\begin{figure}[H]
\centering
\begin{tikzpicture}[x=1cm,y=1cm,font=\small,
 n/.style={circle,draw=black!70,fill=white,inner sep=0pt,minimum size=4.4mm},
 one/.style={draw=teal!65!black,fill=teal!20}, two/.style={draw=orange!85!black,fill=orange!25}]
\foreach \x/\a/\b/\t in {0/one/one/{$T$},4.9/two/two/{$T'$},9.8/one/two/{$T$ with the branch of~$u$ from~$T'$}} {
 \begin{scope}[xshift=\x cm]
 \foreach \i/\s in {-1/\a,0/\a,1/\b} {
  \draw[black!60,line width=.7pt] (0,0) -- (\i*1.2,-.5);
  \draw[\s,line width=.8pt] (\i*1.2,-.45) -- ++(-.5,-.62) -- ++(1,0) -- cycle;}
 \node[n] at (0,0) {$v$};
 \node[n,minimum size=3.8mm] at (1.2,-.5) {$u$};
 \node[anchor=base] at (0,-1.42) {\t};
 \end{scope}}
\end{tikzpicture}
\caption{Exchanging the branch of~$u$. The history of~$v$ is the same in $T$ and~$T'$, so no node notices it.}\label{fig:join}
\end{figure}
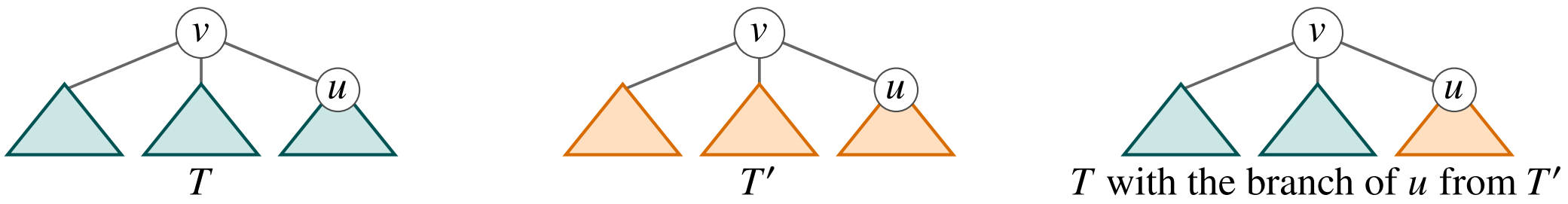
\begin{lemma}\label{lem:branches}
Let $v$ have the same history after turn~$t$ in two full trees $T$ and~$T'$, and let $u$ be its neighbour. If we replace the branch of~$u$ in~$T$ by the one in~$T'$, we get a full tree, and no history after turn~$t$ changes.
\end{lemma}
\begin{proof}
The history of~$v$ contains its input and all its earlier histories. Hence $v$ has the same neighbours in $T$ and~$T'$, so the new tree is full. It also has the same history in both trees after every turn up to~$t$. We show by induction that the claim holds after each of these turns. After turn~$0$, all histories are inputs. If the claim holds before a turn, the same nodes wake up in this turn. A node in a branch reads only nodes of this branch and possibly~$v$, so it reads the same as before the exchange. If $v$ wakes up, it reads the same in $T$ and~$T'$, and thus also in the new tree.
\end{proof}
Now let $P$ be a plan after turn $t\ge1$, and let $h$ be the history of a node~$v$ after turn~$t-1$. If $v$ sleeps in turn~$t$, it can keep its decision. If $v$ wakes up, let $\mathcal T$ be the set of all full trees in which $v$ has the history~$h$. Then $v$ needs one decision that is right in all these trees. We take it from the tree in which $v$ has the least choice.
\begin{fact}\label{fact:worst}
There is a tree $T^*\in\mathcal T$ such that the following two conditions hold for every neighbour~$x$ of~$v$.
\begin{enumerate}[label=(\alph*),nosep]
\item If $v$ reserves or warns~$x$ in~$T^*$, then $x$ warns~$v$ in no tree of~$\mathcal T$.
\item If $v$ reserves~$x$ in~$T^*$, then no other node reserves~$x$ in any tree of~$\mathcal T$.
\end{enumerate}
\end{fact}
\begin{proof}
We start with any tree of~$\mathcal T$. For each~$x$, we take its branch from a tree of~$\mathcal T$ in which $x$ warns~$v$. If there is no such tree, we take it from a tree in which a node other than~$v$ reserves~$x$, if there is one. By Lemma~\ref{lem:branches}, the tree~$T^*$ that we obtain at the end is in~$\mathcal T$. The neighbours of~$v$ and their other neighbours sleep in turn~$t$. In~$T^*$, they therefore have the same histories as in the trees from which we took their branches, and they make the same decisions.

If $x$ warns~$v$ in some tree of~$\mathcal T$, it also does so in~$T^*$. By Definition~\ref{def:plan}(iii), $v$ then neither reserves nor warns~$x$ there, which shows~(a). If $x$ never warns~$v$, but another node reserves~$x$ in some tree of~$\mathcal T$, this also happens in~$T^*$. By Definition~\ref{def:plan}(ii), $v$ then does not reserve~$x$ there, which shows~(b).
\end{proof}
Hence $v$ can keep a reservation from~$T^*$. But a node that $v$ warns in~$T^*$ may reserve~$v$ in another tree, and then $v$ should not warn it yet. We show that there is at most one such node.
\begin{fact}\label{fact:onev}
There is at most one node that reserves~$v$ in some tree of~$\mathcal T$.
\end{fact}
\begin{proof}
We argue by contradiction. Suppose that there are two such nodes, $x$ and~$x'$. We take a tree in which $x$ reserves~$v$, and replace the branch of~$x'$ in it by the branch from a tree in which $x'$ reserves~$v$. By Lemma~\ref{lem:branches}, both now reserve~$v$, which contradicts Definition~\ref{def:plan}(ii).
\end{proof}
We now have both facts that we need, and we can define the new plan. It leaves out at most one warning from~$T^*$.
\begin{definition}\label{def:newplan}
Let $h$ be the history of a node~$v$ after turn~$t-1$. If $v$ sleeps in turn~$t$, then $P'(h)=P(h)$. If $v$ wakes up in turn~$t$, we find its new decision in three steps.
\begin{enumerate}[label=\arabic*.,nosep]
\item We fix a tree~$T^*$ from Fact~\ref{fact:worst} for~$h$, and take the history~$h^*$ that $v$ has in it after turn~$t$.
\item We take the decision~$P(h^*)$. If it is $\textsf{warn}(W)$, we remove from~$W$ all nodes that reserve~$v$ in some tree of~$\mathcal T$, and change the decision to $\textsf{warn}(W')$ for the remaining set~$W'$.
\item We call the resulting decision~$P'(h)$.
\end{enumerate}
\end{definition}
In Figure~\ref{fig:undo}, $v$ wakes up for the second time. In~$T^*$, $u_1$ warns~$v$, and other nodes reserve $u_2$, $u_3$ and~$u_4$, so $v$ warns these three neighbours. Since $u_2$ reserves~$v$ in some tree, $v$ only warns $u_3$ and~$u_4$ before the turn. After one wake-up, two warnings are enough.

\begin{lemma}\label{lem:undo}
Let $t\ge1$. If there is a plan after turn~$t$, then there is also a plan after turn~$t-1$.
\end{lemma}
\begin{proof}
We show that $P'$ is a plan. Each condition of Definition~\ref{def:plan} concerns only nodes within distance two, and at most one of them wakes up in turn~$t$. If none of them wakes up, the condition holds as for~$P$. Otherwise, let $v$ be the node that wakes up.
\begin{enumerate}[label=(\roman*),nosep]
\item Let $v$ reserve nobody after $k$ wake-ups. In~$T^*$, it then warns $|W|\ge k+2$ nodes after $k+1$ wake-ups. By Fact~\ref{fact:onev}, $v$ still warns $|W'|\ge|W|-1\ge k+1$ nodes.
\item The nodes that reserve~$v$ are its neighbours, so they sleep in turn~$t$, and by~$P$, there is at most one of them. Now let $v$ reserve~$x$. Then $v$ also reserves~$x$ in~$T^*$, so by Fact~\ref{fact:worst}(b), no other node reserves~$x$.
\item Let $v$ warn~$x$. Then $x\in W'$, so $x$ does not reserve~$v$, and by Fact~\ref{fact:worst}(a), it does not warn~$v$. Now let $x$ warn~$v$. By Fact~\ref{fact:worst}(a), $v$ neither reserves nor warns~$x$ in~$T^*$, so it does not do so by~$P'$ either.\qedhere
\end{enumerate}
\end{proof}
\begin{lemma}\label{lem:reads}
Let $s\ge1$ be such that every node of every full tree wakes up at most $\Delta-1$ times in rounds $1,\ldots,s$. Then some full tree has neighbours $u$ and~$w$ whose outputs do not fit together after round~$s$.
\end{lemma}
\begin{proof}
We argue by contradiction. Suppose that after round~$s$, all outputs in all full trees fit together. By Lemma~\ref{lem:fit}, there is then a plan after the last turn of round~$s$. We apply Lemma~\ref{lem:undo} to this turn and then to all earlier turns, one after the other. In this way, we obtain a plan at the beginning, which contradicts Lemma~\ref{lem:count}.
\end{proof}

\subsection{One finite tree}\label{subsec:onetree}
In $s$ rounds, a node learns nothing from distance more than~$s$. We can thus cut full trees further away and join them into one network. The next two facts say when a node does not notice a cut and how we join trees.
\begin{fact}\label{fact:local}
Let the nodes within distance~$s$ of a node~$v$ be joined by the same edges in a full tree and in a finite network, and let them have the same inputs and initial states in both. Then $v$ has the same memory and clock in both up to the end of round~$s$.
\end{fact}
\begin{proof}
As in the LOCAL model, information travels over at most one edge per round. Up to the end of round~$s$, the memory and the clock of~$v$ thus depend only on the inputs and initial states of the nodes within distance~$s$.
\end{proof}
\begin{fact}\label{fact:join}
Let $A$ and~$B$ each consist of all nodes within distance~$r\ge1$ of a node in a full tree, and let $p$ be the number of nodes of~$A$. For $n\ge p$, some $n$-node tree of maximum degree~$\Delta$ with locally different identifiers contains $A$ and at least $n/(p+2)-2$ copies of~$B$, and only their leaves get new neighbours.
\end{fact}
\begin{proof}
All nodes of full trees have degree~$\Delta$, so $B$ also has $p$ nodes. We start with~$A$ and add as many copies of~$B$ as fit. A path with two new nodes joins a leaf of each tree to a leaf of the next one. Each tree has at least two leaves, so we use no leaf twice. If nodes are missing, we add a path of new nodes at the end. We choose the identifiers of the new nodes one by one. Each of them only has to differ from the identifiers of at most four nodes within distance two, and there are $4\Delta\ge8$ identifiers. Each copy needs $p+2$ nodes, so at least $(n-p)/(p+2)-1\ge n/(p+2)-2$ copies fit.
\end{proof}

\noindent\textbf{Theorem~\ref{thm:lower}.} \emph{Let $\Delta\ge2$ and $M>4\Delta$. No deterministic self-stabilizing algorithm for maximal matching always stabilizes within $\Delta-1$ wake-ups per node. Moreover, for each such algorithm and every large enough~$n$, a fault in some $n$-node graph of maximum degree~$\Delta$ can force $\Omega(n)$ nodes to wake up at least $\Delta$ times by the time the network stabilizes.}
\begin{proof}
No node sleeps longer than $L$ rounds, so every node of every full tree wakes up for the $\Delta$-th time at some point. Let $s+1$ be the first round in which this happens in some full tree, and let $z$ be a node that wakes up for the $\Delta$-th time in this round. Since a node wakes up at most once per round and $\Delta\ge2$, we have $s\ge1$. No node of any full tree wakes up for the $\Delta$-th time before round~$s+1$, so each of them wakes up at most $\Delta-1$ times in rounds $1,\ldots,s$. By Lemma~\ref{lem:reads}, some full tree thus has neighbours $u$ and~$w$ whose outputs do not fit together after round~$s$.

Let $A$ and~$B$ consist of all nodes within distance $s+2$ of~$u$ and of~$z$ in their full trees. We take the $n$-node tree from Fact~\ref{fact:join} (Figure~\ref{fig:joined}), and start all nodes with clock~$1$ in the state for their input. One tree~$A$ is enough to show that the network is not yet stable after round~$s$. We need many copies of~$B$, because each of them contains one more node~$z$ that wakes up $\Delta$ times.
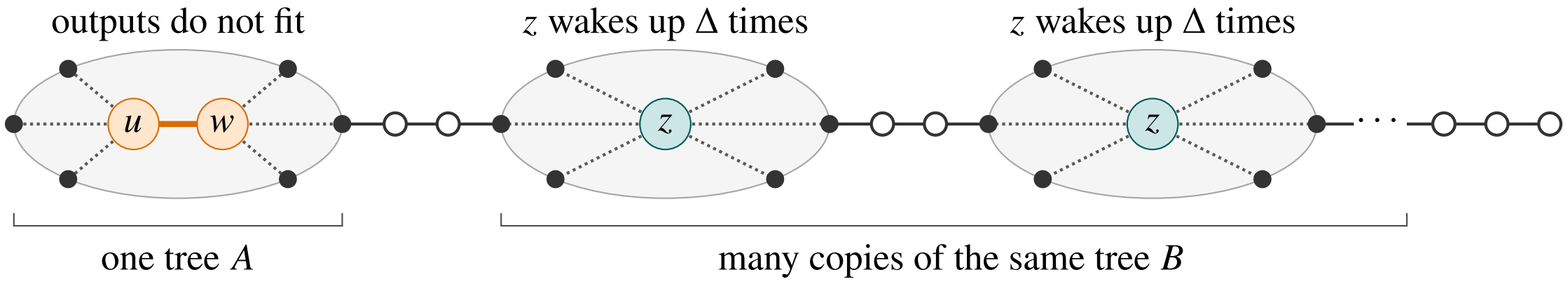
\begin{figure}[H]
\centering
\begin{tikzpicture}[x=1cm,y=1cm,font=\small,
 ce/.style={circle,draw=black!70,fill=white,inner sep=0pt,minimum size=4.8mm},
 leaf/.style={circle,fill=black!80,inner sep=0pt,minimum size=1.7mm},
 ne/.style={circle,draw=black!80,fill=white,line width=.8pt,inner sep=0pt,minimum size=2.1mm}]
\foreach \x in {0,4.6,9.2} \draw[black!35,fill=black!4] (\x,0) ellipse[x radius=1.55,y radius=.7];
\foreach \x/\l/\r in {0/-.42/.42,4.6/0/0,9.2/0/0} {
 \foreach \a/\s in {0/\r,48/\r,-48/\r,132/\l,180/\l,228/\l} {
  \draw[black!65,densely dotted,line width=.8pt] (\x+\s,0) -- ({\x+1.55*cos(\a)},{.7*sin(\a)});
  \node[leaf] at ({\x+1.55*cos(\a)},{.7*sin(\a)}) {};}}
\draw[orange!85!black,line width=1.6pt] (-.42,0) -- (.42,0);
\node[ce,draw=orange!85!black,fill=orange!20] at (-.42,0) {$u$};
\node[ce,draw=orange!85!black,fill=orange!20] at (.42,0) {$w$};
\foreach \x in {4.6,9.2} \node[ce,draw=teal!70!black,fill=teal!20] at (\x,0) {$z$};
\foreach \x in {1.55,6.15} {\draw[black!80,line width=.8pt] (\x,0) -- (\x+1.5,0); \node[ne] at (\x+.5,0) {}; \node[ne] at (\x+1,0) {};}
\draw[black!80,line width=.8pt] (10.75,0) -- (11.1,0) (11.6,0) -- (12.95,0);
\node at (11.35,0) {$\cdots$};
\foreach \x in {11.95,12.45,12.95} \node[ne] at (\x,0) {};
\draw[black!70] (3.05,-.84) -- (3.05,-.96) -- (11.6,-.96) -- (11.6,-.84);
\node[anchor=north] at (7.3,-1) {many copies of the same tree $B$};
\draw[black!70] (-1.55,-.84) -- (-1.55,-.96) -- (1.55,-.96) -- (1.55,-.84);
\node[anchor=north] at (0,-1) {one tree $A$};
\node[anchor=base] at (0,.86) {outputs do not fit};
\foreach \x in {4.6,9.2} \node[anchor=base] at (\x,.86) {$z$ wakes up $\Delta$ times};
\end{tikzpicture}
\caption{The finite tree. Black dots are the leaves of $A$ and~$B$, and white dots are new nodes.}\label{fig:joined}
\end{figure}

The nodes within distance~$s$ of $u$, $w$ and~$z$ are not leaves of $A$ and~$B$, so they keep their neighbours. They thus have the same inputs and initial states as in the full trees. By Fact~\ref{fact:local}, $u$, $w$ and all copies of~$z$ behave as in their full trees up to the end of round~$s$.

Hence the outputs of $u$ and~$w$ do not fit together after round~$s$. Legitimate configurations stay legitimate, so the network does not stabilize before round $s+1$, in which all copies of~$z$ wake up for the $\Delta$-th time. There are at least $n/(p+2)-2=\Omega(n)$ copies, as $p$ depends only on~$\Delta$ and the algorithm.
\end{proof}

\section{Open questions}\label{sec:gap}

For $\Delta\ge2$, at least $\Delta$ wake-ups per node are necessary, and $\Delta+2$ are enough. What is the right number?

In Appendices \ref{app:tight} and~\ref{app:stronger}, we show that our two algorithms cannot stabilize within $\Delta+O(1)$ wake-ups per node and $O(\Delta M)$ rounds. Can another algorithm do this?

In our proof of Theorem~\ref{thm:different}, we use Ramsey's theorem, so we need huge networks. In the LOCAL model, $\Delta^\Delta$ nodes are enough for a deterministic lower bound of $\Omega(\Delta)$ rounds~\cite{BBHORS21}. Are so many nodes also enough in our model?

In this proof, some nodes may also wake up for the first time later than others. Are $\Omega(\Delta)$ wake-ups per node also necessary if all identifiers are different and all nodes wake up in the first round? Fages et al.~\cite{FJR26} ask a similar question for deterministic algorithms in the sleeping model of~\cite{CGP20}.

\section*{AI methodology and proof verification}

We used Anthropic Claude (Opus~5.5, Opus~5.6 and Fable~5.2) and OpenAI Codex (GPT-6 Astra, GPT-6.3 Astra and GPT-6.2 Sol) to assist with the proofs, the text, the figures and the review of sources. The basic idea of the new algorithm is ours, and from this idea we developed the theorems and proofs with the help of AI. The first complete version had 78~pages. After a careful review, we simplified it by rewriting the whole paper from scratch with the help of GPT-6.3 Astra and Opus~5.6. The tools materially affected all sections and appendices of this paper.

All definitions and results, including those in the appendices, are also formalized in Lean~4 with Mathlib v4.29.0, and Lean has checked a proof of every result. The Lean code was generated automatically with the help of AI.

We take full responsibility for the whole paper, including its results, appendices and references.

\clearpage \appendix
\section{The analysis is almost tight}\label{app:tight}

In this appendix we show that the bounds of Theorem~\ref{thm:general} are almost tight. On some graphs, \Match{} needs at least $(\Delta+1)L$ rounds, which is only $L$ rounds less than our bound. If $\Delta\ge2$ and $M\ge2\Delta^2$, some node also wakes up at least $2\Delta-2$ times for $L=2M$ and at least $\Delta$ times for $L=M^2$, while our bounds are $2\Delta+4$ and $\Delta+3$. Finally, we show that \Match{} needs $\Omega(\Delta^2M)$ rounds if each node may wake up only $\Delta+O(1)$ times.

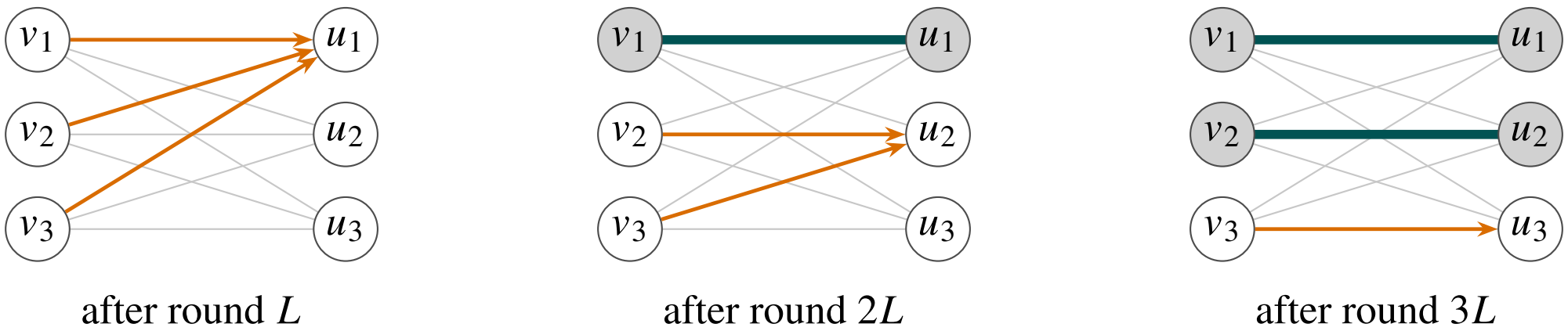
\begin{figure}[H]
\centering
\begin{tikzpicture}[x=1cm,y=.8cm,font=\small,>={Stealth[length=1.7mm]},
 c/.style={circle,draw=black!70,fill=white,inner sep=0pt,minimum size=5.4mm},
 d/.style={c,fill=black!18},
 r/.style={->,orange!85!black,line width=.9pt},
 p/.style={teal!65!black,line width=2.2pt}]
\foreach \s/\x/\t in {1/0/{round $L$},2/5/{round $2L$},3/10/{round $3L$}} {
 \begin{scope}[xshift=\x cm]
 \foreach \i in {1,2,3} \foreach \j in {1,2,3} \draw[black!22] (0,-\i) -- (2.6,-\j);
 \foreach \i in {1,2,3} {
  \ifnum\i<\s \draw[p] (0,-\i) -- (2.6,-\i); \node[d] (u\i) at (0,-\i) {$v_\i$}; \node[d] (v\i) at (2.6,-\i) {$u_\i$};
  \else \node[c] (u\i) at (0,-\i) {$v_\i$}; \node[c] (v\i) at (2.6,-\i) {$u_\i$}; \fi}
 \foreach \i in {1,2,3} {\ifnum\i<\s\else \draw[r] (u\i) -- (v\s); \fi}
 \node at (1.3,-3.85) {after \t};
 \end{scope}}
\end{tikzpicture}
\caption{The execution of Fact~\ref{fact:tight} for $\Delta=3$. Arrows are requests, thick lines are pairs, and grey nodes are taken.}\label{fig:tight}
\end{figure}

We use the complete bipartite graph with the nodes $v_1,\ldots,v_\Delta$ on one side and $u_1,\ldots,u_\Delta$ on the other side. The idea is that in each period of $L$ rounds, all nodes~$v_i$ that still need a partner ask the same candidate. It accepts only one of these requests, so only one new pair appears in each period. In Figure~\ref{fig:tight}, we show this for $\Delta=3$.
\begin{fact}\label{fact:tight}
Let $\Delta\ge1$, $M>2\Delta$ and $L\ge M$. On the complete bipartite graph with the identifiers $1,\ldots,\Delta$ on one side and $\Delta+1,\ldots,2\Delta$ on the other side, \Match{} has an execution that takes at least $(\Delta+1)L$ rounds and in which some node wakes up more than $(\Delta-1)L/(L-M+\Delta)$ times.
\end{fact}
\begin{proof}
Let $v_1,\ldots,v_\Delta$ be the nodes on one side and $u_1,\ldots,u_\Delta$ the nodes on the other side, with $\mathrm{ID}(u_i)=i$ and $\mathrm{ID}(v_i)=\Delta+i$. At the beginning, the nodes~$v_i$ are seeking, the nodes~$u_i$ are candidates, all pointers are~$0$ and all clocks are~$L$. We first describe the execution round by round. Then we count its rounds and the wake-ups of~$u_\Delta$.

In round~$L$, all nodes wake up. The nodes~$v_i$ have no partners and get no requests, so by Rule~3, each of them points at the candidate with the smallest identifier, which is~$u_1$. Then they sleep until round~$2L$. Node~$u_1$ does not see these requests yet, because it reads the states from the start of the round. No rule fits it, and it sets its clock to its wait, which is shorter than~$L$.

We show by induction on~$i$ that in round~$iL$, the nodes $v_i,\ldots,v_\Delta$ choose~$u_i$, and that $u_i$ accepts the request of~$v_i$ before round $(i+1)L$. For $i=1$, we have just seen that these nodes choose~$u_1$. Now let $i\ge2$. By induction, the nodes $u_1,\ldots,u_{i-1}$ are taken before round~$iL$, and $v_i,\ldots,v_\Delta$ have no partners yet. Node~$u_i$ has not received any request so far, and none of its neighbours is a candidate, because each~$v_j$ has only been seeking or taken. No rule has therefore fitted it, so it is still a candidate. It has the smallest identifier among the candidates, so $v_i,\ldots,v_\Delta$ choose it in round~$iL$ by Rule~3.

For $i=1$ and for $i\ge2$, the nodes $v_i,\ldots,v_\Delta$ then sleep until round $(i+1)L$. The wait of~$u_i$ is shorter than~$L$, so $u_i$ wakes up between the rounds $iL$ and $(i+1)L$. By Rule~2, it accepts the request of the sender with the smallest identifier, which is~$v_i$.

We can now count the rounds. Node~$v_\Delta$ chooses~$u_\Delta$ in round~$\Delta L$ and then sleeps until round $(\Delta+1)L$. Before this round, it is seeking and thus not \emph{settled}, so the network does not stabilize earlier.

Now we count the wake-ups of~$u_\Delta$, which is a candidate from the beginning up to round~$\Delta L$. It wakes up in round~$L$ and then every $L-M+\Delta$ rounds, because this is its wait. In the rounds $L,\ldots,\Delta L$, it therefore wakes up $1+\lfloor(\Delta-1)L/(L-M+\Delta)\rfloor$ times, which is more than $(\Delta-1)L/(L-M+\Delta)$.
\end{proof}

\noindent We now use this fact for the two values of~$L$ from the beginning of this appendix. Let $\Delta\ge2$ and $M\ge2\Delta^2$. For $L=2M$, the bound of Fact~\ref{fact:tight} is
\[
\frac{2(\Delta-1)M}{M+\Delta}=2(\Delta-1)-\frac{2(\Delta-1)\Delta}{M+\Delta}>2\Delta-3 ,
\]
so some node wakes up at least $2\Delta-2$ times. For $L=M^2$, the bound is $(\Delta-1)M^2/(M^2-M+\Delta)$. This is at least $\Delta-1$, because $M\ge\Delta$, so some node wakes up at least $\Delta$ times.

Finally, we show that with few wake-ups, \Match{} needs many rounds. If nodes wake up only $\Delta+C$ times, then $L$ has to be large, and then the number of rounds in Fact~\ref{fact:tight} is large as well.

\begin{fact}\label{fact:rounds}
Let $\Delta\ge1$, $M>2\Delta$, $L\ge M$ and $C\ge0$. If in every execution of \Match{} on the graph of Fact~\ref{fact:tight}, each node wakes up at most $\Delta+C$ times by the time the network stabilizes, then some execution on this graph takes more than $\Delta^2M/(2C+2)$ rounds.
\end{fact}

\begin{proof}
By Fact~\ref{fact:tight}, some node wakes up more than $(\Delta-1)L/(L-M+\Delta)$ times, so this number is less than $\Delta+C$. We multiply by $L-M+\Delta$ and obtain $(\Delta-1)L<(\Delta+C)(L-M+\Delta)$. This is the same as
\[
(C+1)L>(\Delta+C)(M-\Delta) .
\]
Since $M>2\Delta$, the right-hand side is at least $\Delta M/2$, so $L>\Delta M/(2C+2)$. The execution of Fact~\ref{fact:tight} thus takes at least $(\Delta+1)L>\Delta^2M/(2C+2)$ rounds.
\end{proof}

\section{Different identifiers and random bits}\label{app:different}

In this appendix we prove Theorem~\ref{thm:different}. The idea is the same as in Section~\ref{sec:lower}. As long as no node of a full tree has woken up $\Delta$ times, the outputs of two neighbours in some full tree do not fit together, and we join finite parts of full trees into one tree. Now all identifiers of this tree have to be different, and this causes two new problems.
\begin{itemize}[nosep]
\item A full tree contains the same identifier many times, but our finite tree may contain it only once. We therefore choose full trees in which equal identifiers are far apart.
\item In Section~\ref{sec:lower}, the size of a part grows with the number of rounds. Now the algorithm may depend on~$n$, so a node may sleep for more than $n$ rounds, and a part could have more than $n$ nodes. We show that much smaller parts are enough if white and black nodes wake up at different times.
\end{itemize}

We solve them in this order. First, we choose the full trees such that equal identifiers are far apart. Then we divide the rounds before the first $\Delta$-th wake-up into blocks and show that the size of a part only has to grow with the number of blocks, if only nodes of one colour wake up in each of them. After that, we choose the identifiers and the initial clocks such that there are such blocks and their number is bounded. At the end, we join the parts into one finite tree and prove the theorem.

Theorem~\ref{thm:different} is about randomized algorithms, which may use finitely many new random bits whenever a node wakes up. Such an algorithm only has to reach a legitimate configuration with probability~$1$, but every legitimate configuration has to stay legitimate for all random bits. Until Section~\ref{subsec:proofdiff}, however, we consider only deterministic algorithms. There, we fix all random bits in advance, and the randomized algorithm then behaves like a deterministic one.

\subsection{Equal identifiers far apart}\label{subsec:parts}
In a full tree of Section~\ref{sec:lower}, every white identifier could be next to every black one, so the same identifier may appear twice within a short distance. Now we allow only some of these combinations, and we describe them by a graph on the identifiers.

\begin{definition}\label{def:idgraph}
An \textbf{ID graph} is a finite non-empty bipartite graph~$H$ whose vertices are identifiers and in which every vertex has exactly $2\Delta$ neighbours. The vertices on one side are white, and those on the other side are black. A \textbf{full tree for~$H$} is an infinite tree in which every node has exactly $\Delta$ neighbours, their identifiers are different, and each of these identifiers is a neighbour of the identifier of the node in~$H$.
\end{definition}

\noindent Such graphs have already been used to prove lower bounds in the LOCAL model~\cite{BCG22} and for local computation algorithms~\cite{BGR21}. In Section~\ref{sec:lower}, $H$ was the complete bipartite graph with $2\Delta$ white and $2\Delta$ black identifiers. We run the algorithm on all full trees for~$H$ as in Section~\ref{subsec:histories}, with two changes. All white nodes start with the same clock value, and so do all black nodes, but the two values may be different. Moreover, each round now has one turn for each vertex of~$H$ instead of $4\Delta$ turns.

The next fact says that the main result of Sections \ref{subsec:promises} and~\ref{subsec:undo} is still true for these trees.

\begin{fact}\label{fact:readsH}
Let $H$ be an ID graph, and let $s\ge1$ be such that every node of every full tree for~$H$ wakes up at most $\Delta-1$ times in rounds $1,\ldots,s$. Then some full tree for~$H$ has neighbours $u$ and~$w$ whose outputs do not fit together after round~$s$.
\end{fact}

\begin{proof}
This is Lemma~\ref{lem:reads} for~$H$, and we can use the same proof. We only have to check the places in which the algorithm, the identifiers or the initial clocks matter.
\begin{itemize}[nosep]

\item The algorithm now only has to be correct if all identifiers are different, which is not true in a full tree. We can still run it there, because its rules are local, and the proof never uses that it is correct on full trees.

\item The history of a node must determine when the node wakes up. This is still true, because the identifier determines the colour, and the colour determines the initial clock value.

\item When we exchange a branch in Lemma~\ref{lem:branches}, all edges inside the branches stay the same and $v$ keeps its neighbours, so we again obtain a full tree for~$H$.

\item In Lemma~\ref{lem:count}, the nodes of~$G_P$ are now the vertices of~$H$. Each identifier still has $2\Delta$ possible neighbours, so as in Fact~\ref{fact:arrows}, at least $\Delta+1$ edges leave every node of~$G_P$. Hence at least $\Delta+1$ edges enter some node of~$G_P$, and the rest of the proof stays the same.\qedhere
\end{itemize}
\end{proof}

We also want equal identifiers to be far apart. For this, it is enough that $H$ has no short cycle.

\begin{fact}\label{fact:far}
Let $r\ge1$, and let $H$ be an ID graph without cycles of length at most~$2r$. Then for every node~$v$ of a full tree for~$H$, all nodes within distance~$r$ of~$v$ have different identifiers.
\end{fact}

\begin{proof}
We argue by contradiction. Suppose that two nodes within distance~$r$ of~$v$ have the same identifier. The path between them has at most $2r$ edges. Neighbours in the tree have identifiers that are neighbours in~$H$, so the identifiers on this path form a walk in~$H$. This walk never goes back along the edge that it has just used, because then some node on the path would have two neighbours with the same identifier. Both ends of the path have the same identifier, so the walk returns to its first vertex and thus contains a cycle of length at most~$2r$. This contradicts the assumption that $H$ has no such cycle.
\end{proof}

\subsection{Information travels slowly}\label{subsec:cut}
We now show how large a part of a full tree has to be. In this section and in the next one, $H$ is any fixed ID graph, and we have fixed the initial clock value of each colour. No node sleeps longer than $L$ rounds, so every node wakes up at least $\Delta$ times in the first $\Delta L$ rounds. The first round in which a node of some full tree for~$H$ wakes up for the $\Delta$-th time is called the \textbf{critical round}.

We want to cut a part out of a full tree such that the node in its centre does not notice the cut before the critical round. In Section~\ref{subsec:onetree}, we have used that information travels over at most one edge in each round. This is also true for a longer period of time if only nodes of one colour wake up in it. Indeed, a white node reads only black nodes, and if these sleep during the whole period, it can learn from them only what they already knew at its start.

\begin{definition}\label{def:good}
We divide the rounds before the critical round into \textbf{blocks} of consecutive rounds. A block is \textbf{good} if it has only one round, or if all nodes of full trees for~$H$ that wake up in it have the same colour.
\end{definition}

\noindent By the next lemma, the distance from the centre to the cut only has to grow with the number of blocks and not with the number of rounds.

\begin{lemma}\label{lem:cut}
Let the rounds before the critical round be divided into at most $R$ good blocks. Let $c$ be a node of a full tree for~$H$, and let $A$ consist of all nodes within distance $R+2$ of~$c$. Let $T$ be a finite tree that contains~$A$ and in which only the leaves of~$A$ have other neighbours. If all nodes within distance $R+1$ of~$c$ start with the same clock and memory in~$T$ as in the full tree, then until the critical round begins, $c$ and its neighbours have the same histories, memories and clocks in both trees.
\end{lemma}

\begin{proof}
At any time, we call a node of~$A$ \textbf{right} if its history, its memory and its clock are the same in both trees. We show by induction on~$j$ that after $j$ blocks, all nodes within distance $R+1-j$ of~$c$ are right, as in Figure~\ref{fig:cut}. There are at most $R$ blocks, so $c$ and its neighbours are then right until the critical round begins.
\begin{figure}[H]
\centering
\begin{tikzpicture}[x=1.05cm,y=.56cm,font=\small,
 ok/.style={circle,draw=teal!65!black,fill=teal!30,line width=.8pt,inner sep=0pt,minimum size=3.4mm},
 no/.style={circle,draw=black!45,fill=white,inner sep=0pt,minimum size=3.4mm}]
\node[anchor=east] at (-.5,1) {distance from $c$};
\foreach \d in {0,...,6} \node at (\d,1) {\d};
\foreach \j/\t in {0/{at the beginning},1/{after 1 block},2/{after 2 blocks},3/{after 3 blocks},4/{after 4 blocks}} {
 \node[anchor=east] at (-.5,-\j) {\t};
 \draw[black!40] (0,-\j) -- (6,-\j);
 \foreach \d in {0,...,6} {\ifnum\numexpr\d+\j<6 \node[ok] at (\d,-\j) {}; \else \node[no] at (\d,-\j) {}; \fi}}
\end{tikzpicture}
\caption{The nodes on a path from~$c$ to a leaf for $R=4$. Filled nodes have the same history, memory and clock in both trees.}\label{fig:cut}
\end{figure}
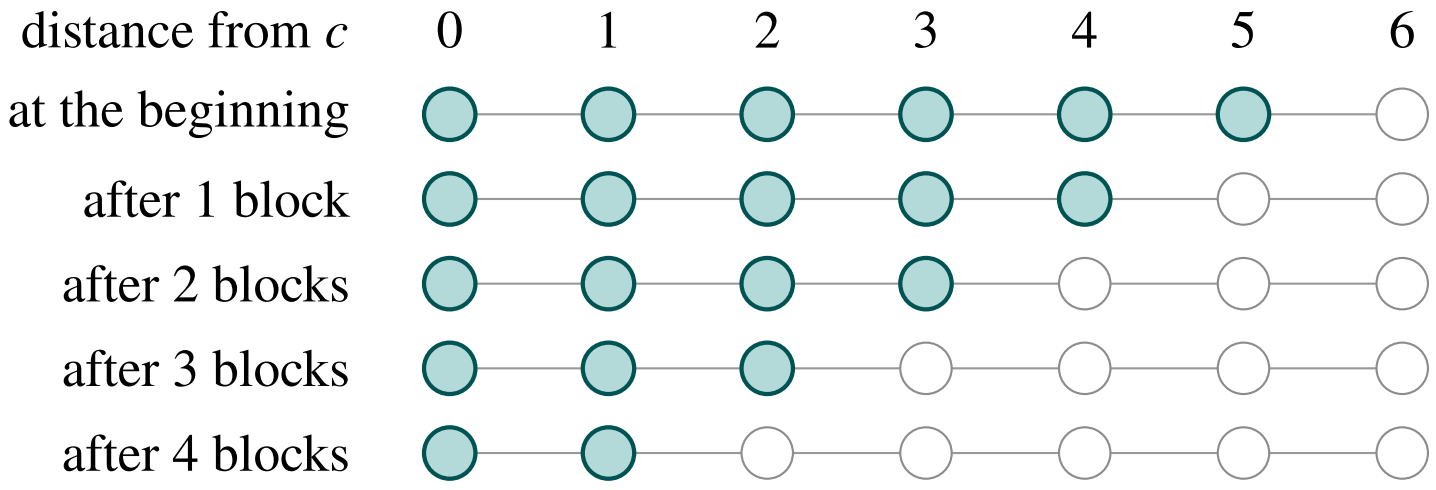

For $j=0$, we look at the nodes within distance $R+1$ of~$c$. They are not leaves of~$A$, so they have the same neighbours and thus the same input in both trees. By assumption, they also start with the same clock and memory, so they are right.

Now suppose that before some block, all nodes within distance~$i$ of~$c$ are right. We show that after this block, all nodes within distance $i-1$ are right. The block is good, so it has only one round, or only nodes of one colour wake up in it.

In the first case, a node within distance $i-1$ can read only its neighbours, which are right at the start of the round. It thus does the same in both trees and remains right.

In the second case, let the nodes that wake up in the full trees be white. A right black node has the same clock in both trees and sleeps during the whole block in the full tree. It therefore also sleeps in~$T$ and remains right. A white node within distance $i-1$ reads only its black neighbours. As we have just seen, they are right during the whole block, so the white node remains right too. If the nodes that wake up are black, we exchange the colours.
\end{proof}

\subsection{Few busy blocks}\label{subsec:types}
To use Lemma~\ref{lem:cut}, we need few blocks, and all of them have to be good. Our goal is therefore to choose the initial clocks such that white and black nodes never wake up in the same block. For this, we have to know in which block a node wakes up next, and we can control this only for a bounded number of different histories. We need three statements for this. We prove one of them here and one in each of the next two sections.
\begin{itemize}[nosep]

\item If similar nodes always wake up in the same block, then nodes wake up only in a few blocks. The histories thus stay small, and there are only a few kinds of them.

\item We can choose the identifiers such that similar nodes always wake up in the same block.

\item We can then choose the initial clocks such that white and black nodes always wake up in different blocks.
\end{itemize}

In this section, we show the first of these statements for any division of the rounds into blocks. We first define when two nodes are similar.

\begin{definition}\label{def:type}
Two nodes have the same \textbf{type} if they have the same colour and the history of one becomes the history of the other when we rename the identifiers in it without changing their order. Here we ignore the number~$M$ in the inputs, which is the same for all nodes.
\end{definition}

\noindent For example, let $\Delta=2$, so that every full tree is a path. Suppose that a white node~$12$ has woken up once, before its neighbours $7$ and~$31$. Its history then describes a part of the path, for example $3-7-12-31-15$. If the history of a white node~$40$ describes the part $20-21-40-60-50$ in the same way, then both nodes have the same type, because the five identifiers have the same order in both parts. Two nodes of the same type have woken up equally often, and a node gets a new type whenever it wakes up.

\begin{definition}\label{def:regular}
A block is \textbf{busy} if a node of some full tree for~$H$ wakes up in it. A block is \textbf{regular} if for each type that occurs at its start, either all nodes of this type wake up in the block or none of them does.
\end{definition}

\noindent We want to show that only a bounded number of blocks are busy if all blocks are good and regular. First, we bound the number of types. It depends on how far a node can be from the nodes that appear in its history.

\begin{definition}\label{def:radius}
The \textbf{radius} of the history of a node~$v$ is the largest distance from~$v$ to a node whose input has reached~$v$.
\end{definition}

\noindent At the beginning, all histories have radius~$0$. In the example above, both histories have radius~$1$, because they contain the inputs of the node and of its two neighbours.

\begin{fact}\label{fact:radius}
If all blocks so far were good and at most $j$ of them were busy, then all histories have radius at most~$j$.
\end{fact}

\begin{proof}
Histories change only in busy blocks, so it is enough to show that the largest radius grows by at most one in a good block. When a node~$v$ wakes up, it adds the histories of its neighbours to its own, and seen from~$v$, everything in them is at most one edge further away. If the block has only one round, these are histories from the start of the block. Otherwise, only nodes of one colour wake up in the block. The neighbours of~$v$ then sleep during the whole block, so they also still have their histories from its start.
\end{proof}

Before the critical round, every node has woken up fewer than $\Delta$ times. From now on, we therefore only consider histories from times at which this is true for all nodes of the full tree.

\begin{fact}\label{fact:types}
For every $j\ge0$, there is an integer~$r_j$ that depends only on $\Delta$ and~$j$ and has the following property. For all algorithms, all identifiers and all initial clocks together, there are at most $r_j$ types of histories of radius at most~$j$.
\end{fact}

\begin{proof}
A history of radius at most~$j$ contains only the inputs of nodes within distance~$j$, and the number of these nodes depends only on $\Delta$ and~$j$. The identifiers in these inputs can have only finitely many different orders, even if some of them are equal. Moreover, each of these nodes has woken up fewer than $\Delta$ times, so there are only finitely many orders of their wake-ups, even if some wake-ups happen at the same time. The colour of the node, the order of the identifiers and the order of the wake-ups determine the type.
\end{proof}

We now show why only a few blocks are busy. In each block that is busy and regular, some node wakes up together with all other nodes of its type, so this type disappears. New types can appear, but their nodes have woken up more often. We show in an example how we measure this progress.

Let $\Delta=3$. At the beginning, there can be eight types, four for each colour, because it only matters how many neighbours have a smaller identifier than the node itself. Suppose that in the first busy block, all white nodes wake up once and all black nodes sleep. Then the four white types disappear. The history of each white node now contains the identifiers of ten nodes, and these can have many different orders, so thousands of new types can appear. We write down the number of types without a wake-up and the number of types with one wake-up. Before the block, this is the vector $(8,0)$, and after the block, it is, for example, $(4,5000)$. We compare vectors lexicographically, so the new vector is smaller, because its first entry is smaller.

The following fact says that the vector can get smaller only a bounded number of times, although its later entries may grow.

\begin{fact}\label{fact:vectors}
Let $r_0,r_1,\ldots$ be non-negative integers and let $\ell\ge1$. There is an integer~$b$ such that every sequence $x_0,x_1,\ldots$ of vectors of $\ell$ non-negative integers has at most $b$ members if each vector is lexicographically smaller than the previous one and no entry of~$x_j$ is larger than~$r_j$.
\end{fact}

\begin{proof}
We first show by contradiction that no such sequence is infinite. Suppose that there is an infinite one. Its first entry never grows, so it changes only finitely often. After its last change, the second entry never grows, so it also changes only finitely often, and so on. After some time, no entry changes any more. This contradicts the assumption that each vector is smaller than the previous one.

We now show that there is a common bound. We arrange all finite sequences with these properties in a tree, in which we get the children of a sequence by adding one more vector. The entries of this vector are bounded, so every sequence has only finitely many children. By K\H{o}nig's lemma, such a tree is finite or has an infinite path. An infinite path would be an infinite sequence, which does not exist. The tree is thus finite, and we take the length of its longest sequence as~$b$.
\end{proof}

We can now bound the number of busy blocks.

\begin{lemma}\label{lem:blocks}
There is an integer~$b$ that depends only on~$\Delta$ and has the following property. If at some time before the critical round, all blocks so far were good and regular, then fewer than $b$ of them were busy.
\end{lemma}

\begin{proof}
For $k\le\Delta-2$, let $t_k$ be the number of types with exactly $k$ wake-ups that occur in the full trees for~$H$ at a given time. We do not need the types with $\Delta-1$ wake-ups, because their nodes do not wake up again before the critical round. We look at the vector $(t_0,\ldots,t_{\Delta-2})$ at the beginning and after each busy block. By Facts \ref{fact:radius} and~\ref{fact:types}, no entry is larger than~$r_j$ after $j$ busy blocks. We show below that the vector gets lexicographically smaller in each busy block. By Fact~\ref{fact:vectors}, there are then at most $b$ such vectors, where $b$ depends only on~$\Delta$. One of them is the vector at the beginning, so fewer than $b$ blocks were busy.

We now show that the vector gets smaller in a busy block. Among the nodes that wake up in this block, let $v$ be one with the smallest number~$k$ of earlier wake-ups. Before the critical round, no node wakes up for the $\Delta$-th time, so $k\le\Delta-2$.
\begin{itemize}[nosep]

\item The numbers $t_0,\ldots,t_{k-1}$ do not change. All nodes with fewer than $k$ earlier wake-ups sleep during the block, so they keep their types, and no other node has fewer than $k$ wake-ups afterwards.

\item The number~$t_k$ gets smaller. The block is regular, so all other nodes of the same type as~$v$ wake up too, and this type disappears. No new type with $k$ wake-ups appears, because every node that wakes up in the block has more than $k$ wake-ups afterwards.
\end{itemize}
The numbers after~$t_k$ may grow, but the first entry that changes is~$t_k$. Hence the vector gets lexicographically smaller.
\end{proof}

\subsection{Similar nodes wake up in the same block}\label{subsec:slow}
We now choose the identifiers such that nodes of the same type always wake up in the same block. It is enough to do this for the at most $r_b$ types of radius at most~$b$, where $b$ is the number from Lemma~\ref{lem:blocks}. We will see that no other types occur before the critical round.

First, we fix the blocks and the possible initial clocks. White nodes start with clock~$1$. For the black nodes, we will try $C=(r_b)^2+1$ different clock values in Section~\ref{subsec:clocks} and then choose one of them. We will see that each pair of a white and a black type rules out at most one of these values, so at least one value remains. The values have to be far apart. We therefore assume that $L\ge C$ and use blocks of $d=\lfloor L/C\rfloor$ rounds with the numbers $0,1,\ldots$. The case $L<C$ is easy, and we come back to it at the end of the proof of Lemma~\ref{lem:good}.

Black nodes start with clock $1+ad$ for some $a\in\{0,\ldots,C-1\}$. This is at most~$L$, because $ad\le(C-1)d\le L-d$. White nodes thus wake up for the first time at the beginning of block~$0$, and black nodes at the beginning of block~$a$. How many blocks are there before the critical round? This round is at most~$\Delta L$, and $d\ge L/(2C)$ because $L\ge C$. Hence there are at most $R=2\Delta C$ such blocks.

When does a node wake up next? Its history says what it has read at each wake-up. We can therefore compute its waits one after another, even if we know neither the rest of the tree nor the clocks.

\begin{definition}\label{def:delay}
Let $W$ be the sum of all waits that a node has chosen according to its history, so $W=0$ before its first wake-up. The \textbf{delay} of this history is $\lfloor W/d\rfloor$.
\end{definition}

\noindent The node wakes up next exactly $W$ rounds after its first wake-up. A white node with delay~$i$ thus wakes up next in block~$i$, and a black node with delay~$i$ in block $a+i$.

For example, let $d=20$, and consider a history from which we compute the waits 30 and~45. Then $W=75$, so the delay of this history is~$3$. If the node is white, it wakes up next in block~$3$. If it is black, it wakes up next in block~$4$ for $a=1$ and in block~$5$ for $a=2$. For another~$a$, other histories may occur, but the delay of each history stays the same.

Only a few different delays are possible. A node has woken up at most $\Delta-1$ times, so $W\le(\Delta-1)L$. Since $L/d\le2C$, the delay is at most $2(\Delta-1)C$, and there are at most $2(\Delta-1)C+1\le R$ different delays. We use this to choose the identifiers.

\begin{lemma}\label{lem:choice}
For every integer $m\ge1$, there is an integer~$P$ that depends only on $\Delta$ and~$m$ and has the following property. For every deterministic algorithm with $L\ge C$, every set of $P$ identifiers contains $m$ identifiers such that any two histories that contain only these identifiers have the same delay if they have the same type and radius at most~$b$.
\end{lemma}

\begin{proof}
We have not chosen the identifiers of our trees yet, so we do not know which histories will occur. For this reason, we look at all possible histories. We first explain the argument for one type and then repeat it for all other types of radius at most~$b$.

Consider the type of node~$12$ in the example after Definition~\ref{def:type}. Its histories contain five identifiers. The type tells us where to put the smallest of them, where to put the next one, and so on. For every set of five identifiers, there is thus exactly one history of this type, as in Figure~\ref{fig:ramsey}. We can compute its delay, even if no node of our trees will ever have this history. In the first row of the figure, for example, node~$12$ has woken up once and has read the initial states of the nodes $7$ and~$31$, which depend only on their inputs. We can therefore ask the algorithm which wait it chooses. Here it is~45, so the delay is~$2$ for $d=20$. If a history contains more wake-ups, we go through them one after another. Some combinations of memories may never occur in an execution, and the algorithm may have no rule for them. We then choose any new memory and any wait in $[1,L]$, always the same for the same combination. In this way, every set of five identifiers gets a number.

We want this number to be the same for all sets of five identifiers. Ramsey's theorem~\cite{Ram30} says that if every set of five identifiers gets one of $R$ numbers, then every large enough set of identifiers contains a large subset in which all sets of five have the same number. There are at most $R$ different delays, so we can use this theorem.
\begin{figure}[H]
\centering
\begin{tikzpicture}[x=1.05cm,y=.72cm,font=\small,
 wh/.style={circle,draw=black!70,fill=white,inner sep=0pt,minimum size=5.4mm},
 bl/.style={circle,fill=black!78,text=white,inner sep=0pt,minimum size=5.4mm}]
\node at (-3.1,1) {five identifiers};
\node at (2,1) {history of the same type};
\node at (6.2,1) {wait};
\node at (8.1,1) {delay};
\foreach \y/\s/\a/\b/\c/\d/\e/\v/\w in {0/{3, 7, 12, 15, 31}/3/7/12/31/15/45/2,-1/{20, 21, 40, 50, 60}/20/21/40/60/50/110/5,-2/{4, 5, 6, 8, 9}/4/5/6/9/8/52/2} {
 \node at (-3.1,\y) {$\{\s\}$};
 \draw[black!55] (0,\y) -- (4,\y);
 \node[wh] at (0,\y) {\a}; \node[bl] at (1,\y) {\b};
 \node[wh,draw=orange!85!black,line width=1.2pt] at (2,\y) {\c};
 \node[bl] at (3,\y) {\d}; \node[wh] at (4,\y) {\e};
 \node at (6.2,\y) {\v}; \node at (8.1,\y) {\w};
 \draw[->,black!60] (-1.45,\y) -- (-.65,\y); \draw[->,black!60] (4.65,\y) -- (5.6,\y); \draw[->,black!60] (6.75,\y) -- (7.65,\y);}
\end{tikzpicture}
\caption{One type assigns a delay to every set of five identifiers. The waits are only an example for $d=20$.}\label{fig:ramsey}
\end{figure}
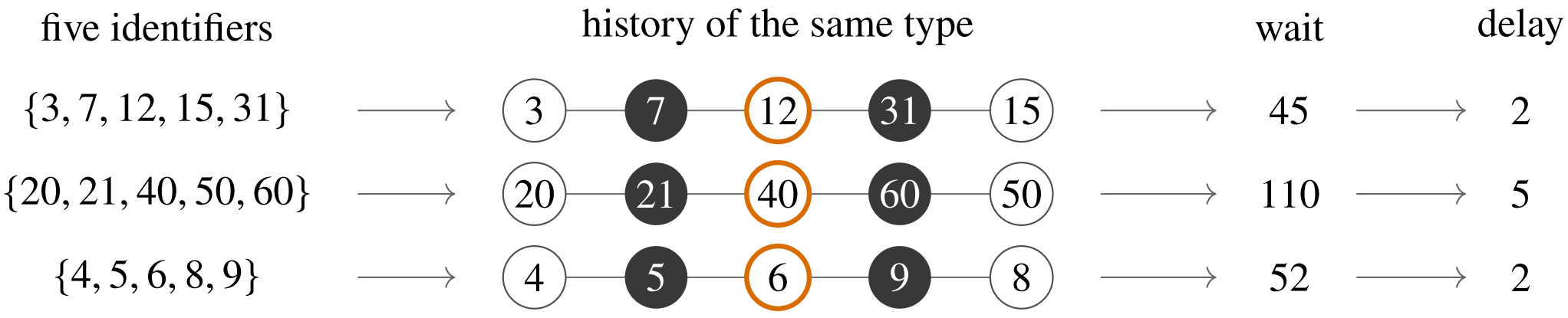

We do this for all types of radius at most~$b$, one after another. The first type gives us a subset in which all its histories have the same delay. Inside this subset, we do the same for the second type, and so on. What we have reached for one type stays true in all smaller subsets. If the histories of a type contain $q$ identifiers, we use sets of $q$ instead of five identifiers.

There are at most $r_b$ types, and this number does not depend on the algorithm. If we start with $P$ identifiers and $P$ is large enough, at least $m$ of them thus remain at the end. This is a standard way to use Ramsey's theorem for distributed algorithms~\cite{NS95}.
\end{proof}

\subsection{White and black nodes wake up in different blocks}\label{subsec:clocks}
We now choose the graph~$H$ and the initial clocks such that all blocks are good. We need two facts. The first one gives us the graph.

\begin{fact}\label{fact:girth}
For every $g\ge1$, there is a finite bipartite graph without cycles of length at most~$g$ in which every vertex has exactly $2\Delta$ neighbours. Moreover, it consists of two disjoint graphs, each with vertices on both sides.
\end{fact}

\begin{proof}
Erd\H{o}s and Sachs~\cite{ES63} showed that there is a finite graph without cycles of length at most~$g$ in which every vertex has $2\Delta$ neighbours. To make it bipartite, we replace each vertex by a white and a black copy, and each edge by two edges between copies of different colours. Every vertex still has $2\Delta$ neighbours. Every cycle of the new graph gives a closed walk of the same length in the old graph that never goes back along the edge it has just used. Such a walk contains a cycle, so the new graph has no cycle of length at most~$g$ either. We take two disjoint copies of the new graph.
\end{proof}

We call the two disjoint graphs the \textbf{halves} of~$H$. Each of them is itself an ID graph. The second fact gives us the clocks. By Lemma~\ref{lem:choice}, we can choose the identifiers such that every type of radius at most~$b$ has a fixed delay, and we know these delays before we choose the initial clock of the black nodes.

\begin{fact}\label{fact:shift}
Let $L\ge C$, and let the identifiers of~$H$ be such that any two histories of the same type and of radius at most~$b$ have the same delay. Then there is a number $a\in\{0,\ldots,C-1\}$ with the following property. If white nodes start with clock~$1$ and black nodes with clock $1+ad$, then the next wake-ups of a white node and a black node whose histories have radius at most~$b$ are never in the same block.
\end{fact}

\begin{proof}
Let $i$ be the delay of a white type and $i'$ the delay of a black type, both of radius at most~$b$. The nodes of these two types wake up next in the blocks $i$ and $a+i'$. These blocks are the same only for $a=i-i'$, so this pair of types rules out at most one value of~$a$, as in Figure~\ref{fig:shift}. There are at most $(r_b)^2$ such pairs, but $C=(r_b)^2+1$ values of~$a$, so we can choose a value that no pair rules out.\qedhere
\begin{figure}[H]
\centering
\begin{tikzpicture}[x=.82cm,y=.62cm,font=\small,
 w/.style={circle,draw=black!70,fill=white,inner sep=0pt,minimum size=3.4mm},
 b/.style={circle,fill=black!78,inner sep=0pt,minimum size=3.4mm}]
\foreach \i in {0,...,8} \node at (\i+.5,.95) {\i};
\node[anchor=east] at (-.25,.95) {block};
\foreach \y/\t in {0/{white types},-1/{black types for $a=1$},-2/{black types for $a=2$},-3/{black types for $a=3$}} {
 \node[anchor=east] at (-.25,\y) {\t};
 \draw[black!35] (0,\y-.42) grid[xstep=1,ystep=.84,yshift=0cm] (0,\y-.42);
 \foreach \i in {0,...,9} \draw[black!30] (\i,\y-.42) -- (\i,\y+.42);
 \draw[black!30] (0,\y-.42) -- (9,\y-.42) (0,\y+.42) -- (9,\y+.42);}
\foreach \x/\y in {2/-1,5/-1,2/-2} \fill[orange!30] (\x+.04,\y-.39) rectangle (\x+.96,\y+.39);
\foreach \i in {0,2,5} \node[w] at (\i+.5,0) {};
\foreach \a in {1,2,3} \foreach \i in {0,1,4} \node[b] at (\a+\i+.5,-\a) {};
\end{tikzpicture}
\caption{The next wake-ups of three white and three black types. In the orange blocks, both colours wake up.}\label{fig:shift}
\end{figure}
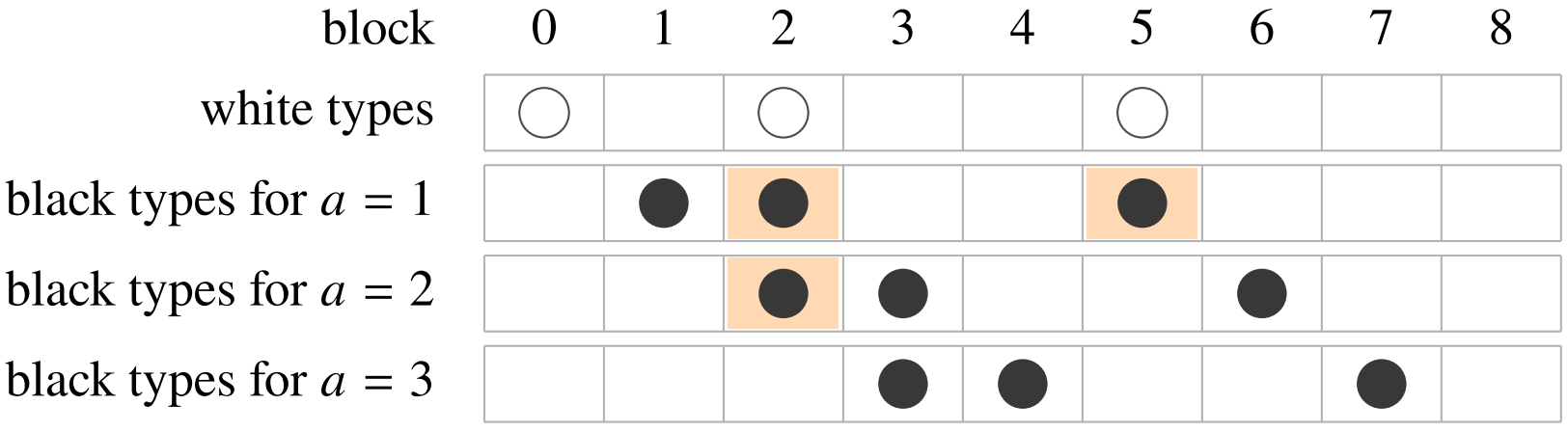
\end{proof}

We now combine the three statements from Section~\ref{subsec:types}. In Table~\ref{tab:numbers}, we collect the numbers that we use. Each of them depends only on~$\Delta$ and on the numbers above it, so all of them depend only on~$\Delta$. After we have chosen the numbers, we look at the algorithm and choose the identifiers of~$H$, and at the very end, we choose the clocks.
\begin{center}
\small
\begin{tabular}{@{}lll@{}}
\toprule
Number & Meaning & Where\\\midrule
$b$ & bound for the number of busy blocks and for the radius of the histories & Lemma~\ref{lem:blocks}\\
$r_b$ & bound for the number of types of radius at most~$b$ & Fact~\ref{fact:types}\\
$C=(r_b)^2+1$ & number of clock values that we try for the black nodes & Section~\ref{subsec:slow}\\
$R=2\Delta C$ & bound for the number of blocks & Section~\ref{subsec:slow}\\
$m$ & number of vertices of~$H$ & Fact~\ref{fact:girth}\\
$P$ & number of identifiers from which we choose those of~$H$ & Lemma~\ref{lem:choice}\\
\bottomrule
\end{tabular}
\par\nobreak
\captionof{table}{The numbers in the proof of Lemma~\ref{lem:good}, in the order in which we choose them}\label{tab:numbers}
\end{center}

\noindent In the next lemma, we choose~$H$ and the initial clocks for our finite tree. The numbers $R$ and~$P$ depend neither on~$n$ nor on the algorithm, so all our parts have a bounded size. We need the list of clock values at the end of the lemma only for randomized algorithms, where we count the possible choices.

\begin{lemma}\label{lem:good}
There are integers $R$ and~$P$ that depend only on~$\Delta$ and have the following property. For every $n\ge P$, every deterministic algorithm and every set of $P$ of the identifiers $1,\ldots,n$, we can choose an ID graph~$H$ with vertices from this set and an initial clock value for each of its two colours such that

\begin{enumerate}[label=(\alph*),nosep]
\item $H$ has no cycle of length at most $2(R+2)$, and it consists of two disjoint ID graphs, its halves,

\item the rounds before the critical round can be divided into at most $R$ good blocks.
\end{enumerate}

The two clock values always come from a list of at most $R$ pairs, which depends only on $\Delta$ and~$L$.
\end{lemma}

\begin{proof}
We take $R=2\Delta C$ as in Section~\ref{subsec:slow} and a graph~$H$ from Fact~\ref{fact:girth} for $g=2(R+2)$. Let $m$ be the number of its vertices, and let $P$ be the number from Lemma~\ref{lem:choice} for this~$m$. Then (a)~holds for every choice of the identifiers of~$H$. It remains to choose the identifiers and the clocks such that (b)~holds as well.

We begin with the main case $L\ge C$. By Lemma~\ref{lem:choice}, we can choose $m$ of the $P$ identifiers for the vertices of~$H$ such that any two histories of the same type and of radius at most~$b$ have the same delay. White nodes start with clock~$1$, and black nodes with clock $1+ad$ for the number~$a$ from Fact~\ref{fact:shift}. These are $C\le R$ possible pairs of clock values. As we have seen in Section~\ref{subsec:slow}, there are at most $R$ blocks of $d$ rounds before the critical round.

We show by induction that every block that ends before the critical round is good and regular. Suppose that all earlier blocks were good and regular, and look at the next block. We first bound the radius of all histories, because we have chosen the identifiers and the clocks only for histories of radius at most~$b$.
\begin{itemize}[nosep]

\item At the start of the block, all histories have radius at most~$b$. By Lemma~\ref{lem:blocks}, fewer than $b$ of the earlier blocks were busy, so this follows from Fact~\ref{fact:radius}.

\item The block is regular. Nodes of the same type now have the same delay, and the delay and the colour determine the block of the next wake-up. Hence either all nodes of a type wake up in this block or none of them does.

\item The block is good. At its start, the next wake-up of every node is already fixed. Suppose that for some white node, it lies in this block. By Fact~\ref{fact:shift}, it then lies in a later block for every black node, so all black nodes sleep during the whole block. In the same way, all white nodes sleep if some black node wakes up in the block.
\end{itemize}
Hence the next block is also good and regular, and we can go on with the block after it.

If the critical round lies inside a block, we use only the rounds of this block before it. At the start of the block, all histories have radius at most~$b$, so as in the third step, only nodes of one colour wake up in the whole block. The rounds before the critical round therefore form a good block. This shows~(b) for $L\ge C$.

Now let $L<C$. In this case, we use blocks of one round, which are always good. The critical round is at most~$\Delta L$, so there are at most $\Delta C\le R$ blocks before it. We can use any $m$ of the $P$ identifiers for~$H$ and start all clocks with~$1$.
\end{proof}

\subsection{Proof of Theorem~\ref{thm:different}}\label{subsec:proofdiff}
We can now build the finite tree. From now on, $R$ and~$P$ are the numbers from Lemma~\ref{lem:good}, and a \textbf{part} consists of all nodes within distance $R+2$ of one node of a full tree for some ID graph. The number of nodes of a part depends only on~$\Delta$.

As in Section~\ref{subsec:onetree}, we need two parts. In one of them, two outputs do not fit together, and in the other one, a node wakes up $\Delta$ times. All identifiers have to be different, so we take one part from each half of~$H$. Later, we will use the next lemma for randomized algorithms with fixed random bits. For this reason, we do not assume in it that the network always stabilizes.

\begin{lemma}\label{lem:pair}
Let $n\ge P$, and let $I$ be a set of $P$ of the identifiers $1,\ldots,n$. For every deterministic algorithm whose legitimate configurations always stay legitimate, there are two parts with identifiers from~$I$ such that no identifier appears twice in them and the following holds for every tree~$T$ of maximum degree~$\Delta$ with the identifiers $1,\ldots,n$ that contains both parts. If only the leaves of the parts have other neighbours in~$T$ and all other nodes of the parts start with the same clocks and memories as in their full trees, then in some round, a node of the two parts wakes up for the $\Delta$-th time, and before this round, the configuration was never legitimate.
\end{lemma}

\begin{proof}
We choose $H$ and the clock values as in Lemma~\ref{lem:good}. Let $s+1$ be the critical round, and let $z$ be a node of a full tree for~$H$ that wakes up for the $\Delta$-th time in this round. Since $\Delta\ge2$, we have $s\ge1$. There is no edge between the two halves of~$H$, so all identifiers in the tree of~$z$ belong to the same half.

We now look for two outputs that do not fit together in the other half, which we call~$H'$. It is itself an ID graph, and every full tree for~$H'$ is also a full tree for~$H$. By the definition of the critical round, each of its nodes thus wakes up at most $\Delta-1$ times in rounds $1,\ldots,s$. By Fact~\ref{fact:readsH}, some full tree for~$H'$ therefore has neighbours $u$ and~$w$ whose outputs do not fit together after round~$s$.

We take the two parts of all nodes within distance $R+2$ of~$z$ and within distance $R+2$ of~$u$. By Lemma~\ref{lem:good}(a), $H$ has no cycle of length at most $2(R+2)$, so by Fact~\ref{fact:far}, no identifier appears twice in one of these parts. The parts belong to different halves of~$H$, so they have no common identifier either.

Now let $T$ be a tree as in the lemma. By Lemma~\ref{lem:good}(b), the rounds before the critical round can be divided into at most $R$ good blocks. We can therefore use Lemma~\ref{lem:cut} for both parts, first with $c=z$ and then with $c=u$. Hence until round $s+1$ begins, the nodes $z$, $u$ and~$w$ have the same histories, memories and clocks in~$T$ as in their full trees.

After round~$s$, the outputs of $u$ and~$w$ thus do not fit together in~$T$, so the configuration is not legitimate. Legitimate configurations stay legitimate, so it was not legitimate earlier either. In round $s+1$, node~$z$ wakes up for the $\Delta$-th time.
\end{proof}

To use this lemma for many parts at once, we join them into one tree.

\begin{fact}\label{fact:row}
Let at least one part be given, and let no identifier appear twice in all given parts together. If all their identifiers are in $\{1,\ldots,n\}$, then there is a tree of maximum degree~$\Delta$ with the identifiers $1,\ldots,n$ that contains all these parts and in which only their leaves have other neighbours.
\end{fact}

\begin{proof}
We put the parts in a row, similarly to Figure~\ref{fig:joined}, and join each part to the next one by an edge between two leaves. If some identifiers do not occur in the parts, they form a path, which we join to a leaf of the last part. Every part has at least two leaves, so we never use a leaf twice. Hence a leaf has at most two neighbours, all other nodes of the parts still have $\Delta$ neighbours, and $\Delta\ge2$ is the maximum degree.
\end{proof}

We now turn to randomized algorithms. We imagine that all random bits are drawn in advance, for each identifier and each of its wake-ups. All identifiers in our finite tree are different, so different nodes use different bits. An \textbf{outcome} fixes all these bits, and for every outcome, the algorithm is deterministic. The history of a node again determines what the node does, because it contains the identifier of the node and the number of its past wake-ups. Our proofs use only this property of deterministic algorithms, so Lemma~\ref{lem:pair} holds for every outcome.

We divide the identifiers $1,\ldots,n$ into $\lfloor n/P\rfloor$ groups of $P$ identifiers and some remaining ones. By Lemma~\ref{lem:pair}, we find two parts for each group and each outcome. However, these parts may depend on the outcome, while Theorem~\ref{thm:different} asks for one tree. For each group, we therefore look for two parts that we can use for many outcomes.

\begin{definition}\label{def:choice}
A \textbf{choice} for a group consists of two parts with identifiers from this group such that no identifier appears twice in them, a colour for each of their nodes, and an initial clock value for each of the two colours. A choice \textbf{works} for an outcome if its two parts have the property of Lemma~\ref{lem:pair} for this outcome.
\end{definition}

\noindent A choice also tells us how the nodes of the parts start, except for the leaves. The colour of a node determines its clock, and as in Section~\ref{subsec:histories}, its initial memory depends only on its input and not on the random bits. Whether the choice works is decided in the first $\Delta L$ rounds, because every node has woken up at least $\Delta$ times by then. It therefore depends only on finitely many random bits, and we can speak of the probability that the choice works.

\begin{fact}\label{fact:works}
There is a number $K\ge1$ that depends only on~$\Delta$ and has the following property. For every $n\ge P$, every randomized self-stabilizing algorithm and each group, some choice works with probability at least~$1/K$.
\end{fact}

\begin{proof}
We first count the choices that we need. A group has only $P$ identifiers, and the number of nodes of a part depends only on~$\Delta$. By Lemma~\ref{lem:good}, the clock values come from a list of at most $R$ pairs, which does not depend on the outcome. Hence we need at most $K$ choices, where $K$ depends only on~$\Delta$.

By Lemma~\ref{lem:pair}, at least one of these choices works for each outcome. If we add up the probabilities with which they work, we therefore obtain at least one. There are at most $K$ choices, so one of them works with probability at least~$1/K$.
\end{proof}

To prove the theorem, we take such a choice for each group and join the parts of all these choices into one tree.

\par\medskip\noindent\textbf{Theorem~\ref{thm:different}.} \emph{Let $\Delta\ge2$. For every large enough~$n$ and every randomized self-stabilizing algorithm for maximal matching with the identifiers $1,\ldots,n$, a fault in some $n$-node graph of maximum degree~$\Delta$ can force $\Omega(n)$ nodes in expectation to wake up at least $\Delta$ times by the time the network stabilizes.}

\begin{proof}
Let $n\ge P$. There are then $\lfloor n/P\rfloor\ge n/(2P)$ groups. For each group, we take a choice from Fact~\ref{fact:works} that works with probability at least~$1/K$, and we use it whatever the outcome is. By Fact~\ref{fact:row}, one tree with the identifiers $1,\ldots,n$ and maximum degree~$\Delta$ contains the parts of all these choices. The nodes of the parts start as their choice says, except for the leaves. The leaves and all remaining nodes start with any clocks and any allowed memories.

If the choice of a group works for the outcome, then by Lemma~\ref{lem:pair}, some node of its two parts wakes up for the $\Delta$-th time in a round before which the configuration was never legitimate. This is true whatever the rest of the tree looks like, so it is also true in our tree. The node thus wakes up at least $\Delta$ times by the time the network stabilizes. This happens with probability at least~$1/K$ for each of the at least $n/(2P)$ groups, and the nodes of different groups are different. Hence the expected number of nodes that wake up at least $\Delta$ times is at least $n/(2PK)=\Omega(n)$.
\end{proof}

\section{One wake-up less}\label{app:stronger}

In this appendix we prove Theorem~\ref{thm:stronger}. We first look at an example in which nodes of \Match{} accept requests right after a fault, get no partners and still wake up again only $L$ rounds later. Then we describe a longer algorithm, called \MatchPlus{}, in which such nodes wake up earlier. We prove the theorem in the same three steps as in Section~\ref{sec:upper}. We show that every request gets an answer in time, that a node then stays \emph{settled} forever, and that each further attempt rules out one more neighbour. In this way, we see that all nodes are \emph{settled} after $(\Delta+1)L$ rounds, which is $L$ rounds less than in Theorem~\ref{thm:general}.

Why does this save a wake-up? In algorithm \Match, a node~$v$ that finds out that it has no partner may point at a neighbour~$u$ that finds out the same in the same round. Then $u$ can become a candidate, and $v$ may still have to ask it later. In algorithm \MatchPlus, $u$ wakes up before~$v$, and we show that after round $L+M$, $v$ then finds that $u$ is taken or its partner. The neighbour at which $v$ points before its first counted attempt is thus already ruled out, so $v$ needs one attempt less.

\subsection{The longer algorithm}\label{subsec:plusrules}

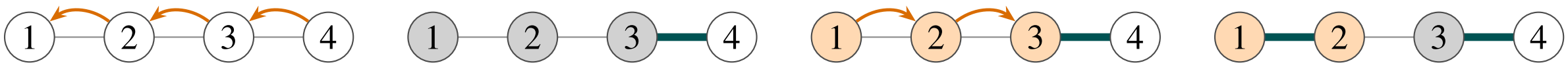
\begin{figure}[H]
\centering
\begin{tikzpicture}[x=1cm,y=1cm,font=\small,>={Stealth[length=1.7mm]},
 c/.style={circle,draw=black!70,fill=white,inner sep=0pt,minimum size=5mm},
 d/.style={c,fill=black!18},
 e/.style={c,fill=orange!30},
 r/.style={->,orange!85!black,line width=.9pt},
 p/.style={teal!65!black,line width=2.2pt}]
\foreach \x in {0,4.05,8.1,12.15} \foreach \i in {0,1,2} \draw[black!45] (\x+\i,0) -- (\x+\i+1,0);
\foreach \x/\i in {4.05/2,8.1/2,12.15/0,12.15/2} \draw[p] (\x+\i,0) -- (\x+\i+1,0);
\foreach \k/\x/\sa/\sb/\sc/\sd in {a/0/c/c/c/c,b/4.05/d/d/d/c,c/8.1/e/e/e/c,d/12.15/e/e/d/c}{
 \node[\sa] (\k1) at (\x,0) {1};
 \node[\sb] (\k2) at (\x+1,0) {2};
 \node[\sc] (\k3) at (\x+2,0) {3};
 \node[\sd] (\k4) at (\x+3,0) {4};
}
\foreach \a/\b in {a4/a3,a3/a2,a2/a1} \draw[r] (\a) to[bend right=38] (\b);
\foreach \a/\b in {c1/c2,c2/c3} \draw[r] (\a) to[bend left=38] (\b);
\foreach \x/\t in {0/{a) before round 1},4.05/{b) \Match, after round 1},8.1/{c) \MatchPlus, after round 1},12.15/{d) \MatchPlus, after round 9}} \node at (\x+1.5,-.72) {\t};
\end{tikzpicture}
\caption{Four candidates that all wake up in round~1. Grey nodes are taken, orange nodes are replying, thick lines are pairs, and arrows are requests of nodes without partners.}\label{fig:chain}
\end{figure}

On the path in Figure~\ref{fig:chain}a), all nodes are candidates. The pointer of node~1 is~$0$, and every other node sends a request to its neighbour with the smaller identifier. Suppose that all four nodes wake up in the same round. In algorithm \Match, nodes 1, 2 and~3 accept the requests that they get, become taken and set their clocks to~$L$. However, node~3 now points at node~4, so it is not the partner of node~2, and for the same reason, node~2 is not the partner of node~1. As Figure~\ref{fig:chain}b) shows, only nodes 3 and~4 form a pair. Nodes 1 and~2 find out only $L$ rounds later that they have no partners. By Lemma~\ref{lem:order}, this can only happen in the first $L$ rounds, because later the sender of a request still sleeps when it gets its answer.

In algorithm \MatchPlus, there is a fourth status. A node that accepts the request of a candidate or of a replying node becomes \textbf{replying} instead of taken, because the sender may turn to another node in the same round. The replying node does not know yet whether it has a partner, so it sleeps for a shorter time than a taken node, and it can send a request itself. In Figure~\ref{fig:chain}c), for example, node~1 now asks node~2, and node~2 asks node~3. Node~3 wakes up first and sees that it has a partner. Node~2 is the next to wake up. It accepts the request of node~1, which is still asleep, and as Figure~\ref{fig:chain}d) shows, all four nodes then have partners.

The state of a node again consists of a pointer in $[0,M-1]$ and a status, which is now candidate, seeking, taken or replying. We say that a node \textbf{looks up} if its pointer is larger than its own identifier, and that it \textbf{looks down} otherwise. For a parameter $L\ge3M$, the wait of a node~$v$ is
\[
\begin{cases}
L-2M+\mathrm{ID}(v)&\text{if $v$ is a candidate, or if $v$ is replying and looks down,}\\
L-M-\mathrm{ID}(v)&\text{if $v$ is replying and looks up,}\\
L-M&\text{if $v$ is seeking and was replying when it woke up,}\\
L&\text{otherwise.}
\end{cases}
\]
All waits are at least $L-2M+1$. In the first two cases, the wait is less than $L-M$, so candidates and replying nodes sleep for a shorter time than all other nodes. We need the third case only for the count in the proof of Theorem~\ref{thm:plus}.
\begin{definition}\label{def:plusrequest}
A node~$v$ \textbf{sends a request} to $u\in N(v)$ if $v$ points at~$u$ and one of the following conditions holds.
\begin{enumerate}[label=(\alph*),nosep]
\item Node $v$ is seeking, and $u$ is a candidate or replying.
\item Both nodes are candidates, and $\mathrm{ID}(u)<\mathrm{ID}(v)$.
\item Both nodes are replying, and they look in the same direction.
\end{enumerate}
\end{definition}
\noindent As in algorithm \Match, the node that gets a request always has the shorter wait. For two replying nodes, this is why the wait depends on the direction. If both look up, for example, then $\mathrm{ID}(u)>\mathrm{ID}(v)$, so $u$ sleeps for $\mathrm{ID}(u)-\mathrm{ID}(v)$ rounds less than~$v$.

Two neighbours that point at each other now form a \textbf{pair} if at least one of them is taken or replying. Each of them is then the \textbf{partner} of the other. The output of a taken or replying node that points at a neighbour is this neighbour, and the output of every other node is `no partner'.

As before, an awake node~$v$ applies the first rule that fits, and if a rule allows several neighbours, $v$ chooses the one with the smallest identifier.
\begin{enumerate}[label=\textbf{Rule \arabic*.},ref=\arabic*,leftmargin=4.9em,labelwidth=4.3em,align=left]
\item If $v$ and a neighbour point at each other, $v$ keeps its pointer. It becomes taken, but a replying node that gets no request stays replying.
\item If $v$ gets requests from seeking nodes, it points at one of them and becomes taken.
\item If $v$ gets other requests, it points at one of their senders and becomes replying.
\item If $v$ sends a request itself, it keeps its pointer. Otherwise, if some of its neighbours are candidates, it points at one of them, but if $v$ is a candidate, it considers only those with a smaller identifier than its own. In both cases, $v$ becomes seeking if it is not a candidate.
\item If $v$ is not a candidate, it becomes one. It points at a neighbour with a smaller identifier than its own and prefers neighbours that are not taken. If all its neighbours have larger identifiers, its pointer becomes~$0$.
\end{enumerate}
If no rule fits, which is only possible for a candidate, $v$ stays a candidate, and its pointer becomes~$0$ unless it points at a neighbour with a smaller identifier. In every case, $v$ finally sets its clock to its new wait.

Rules 1, 4 and~5 play the roles of Rules 1, 3 and~4 of \Match, with two changes. Rule~1 now fits any two neighbours that point at each other, even if they are not a pair yet. By Rule~5, a new candidate points at a neighbour with a smaller identifier, because it can ask only such a neighbour as a candidate.

The main difference is that there are now two ways to accept a request. If $v$ accepts the request of a seeking node, the two nodes form a pair, and $v$ becomes taken by Rule~2. Even if the seeking node is awake in the same round, it keeps its pointer by Rule~4, because it gets no requests itself. A candidate or a replying node, however, can accept another request in this round and turn to its sender. If $v$ accepts the request of such a node, it therefore only becomes replying by Rule~3. When it finds out later that it has a partner, it can stay replying by Rule~1. It becomes taken only if it still gets a request, so that the sender sees that $v$ is no longer free.

We look at Figure~\ref{fig:chain} again and assume that $M=5$ and $L=15$. In round~1, nodes 1, 2 and~3 become replying by Rule~3 and look up, so their waits are 9, 8 and 7 rounds. Node~4 stays a candidate by Rule~4, and its wait is also 9 rounds. In round~8, node~3 becomes taken by Rule~1, because node~2 still asks it. In round~9, node~2 accepts the request of node~1 by Rule~3 and looks down from now on. Nodes 1 and~4 wake up in round~10 and see that they have partners. By Rule~1, node~4 becomes taken, but node~1 stays replying, because it gets no request.

We adapt Definition~\ref{def:settled} to the fourth status.
\begin{definition}\label{def:plussettled}
A node~$v$ is \textbf{settled} if one of the following two conditions holds.
\begin{enumerate}[label=(\alph*),nosep]
\item Node $v$ is taken or replying, and it has a partner.
\item Node $v$ is a candidate and has no partner, and no neighbour of~$v$ with a smaller identifier is a candidate.
\end{enumerate}
As before, a configuration is \textbf{legitimate} if all nodes are \emph{settled}.
\end{definition}
\begin{fact}\label{fact:pluslegit}
In every legitimate configuration of algorithm \MatchPlus, the outputs describe a maximal matching. The configuration stays legitimate, and the outputs never change again.
\end{fact}
\begin{proof}
By Definition~\ref{def:plussettled}, exactly the taken and the replying nodes have partners, so the outputs describe the pairs, which form a matching. We show by contradiction that it is maximal. Suppose that two adjacent nodes have no partners. Both of them satisfy Definition~\ref{def:plussettled}(b), so they are candidates. This contradicts Definition~\ref{def:plussettled}(b) for the node with the larger identifier, because its neighbour with the smaller identifier is a candidate.

It remains to show that the configuration stays legitimate and that the outputs do not change. Let a node~$v$ wake up in this configuration. By Definition~\ref{def:plussettled}, $v$ is taken or replying and has a partner, or it is a candidate without a partner. In the first case, $v$ and its partner point at each other, so by Rule~1, $v$ keeps its pointer and stays taken or replying. In the second case, the matching is maximal, so all neighbours of~$v$ have partners. They are therefore taken or replying and do not point at~$v$, so Rule~1 does not fit and $v$ gets no request. No neighbour is a candidate, so Rule~4 does not fit either, and $v$ stays a candidate without a partner. After the round, each node thus satisfies the same condition as before, and its output has not changed.
\end{proof}

\subsection{Every request gets an answer}\label{subsec:plusanswers}

In this section we show that after round~$L$, no request is still open when its sender wakes up again. This means that the conditions of Definition~\ref{def:plusrequest} no longer hold for this request. Compared with Section~\ref{subsec:requests}, the new part is Lemma~\ref{lem:plusreply} about replying nodes that have no partner. We start with three simple properties.
\begin{lemma}\label{lem:plusbasic}
The following properties hold in every execution of algorithm \MatchPlus.
\begin{enumerate}[label=(\alph*),nosep]
\item Two neighbours that point at each other do so forever.
\item A taken node that has already woken up has a partner and stays taken forever.
\item If a node~$v$ is a candidate at the beginning of a round, then no neighbour of~$v$ becomes a candidate in this round.
\end{enumerate}
\end{lemma}
\begin{proof}
We begin with~(a). Let two neighbours point at each other. By Rule~1, each of them then keeps its pointer whenever it wakes up, so they point at each other forever.

We now prove~(b). Let $v$ be a taken node that has already woken up. We look at the round of its last wake-up, at the end of which $v$ was already taken. It is enough to show that $v$ and some neighbour~$u$ point at each other at the end of this round. By~(a), $u$ then remains the partner of~$v$, and by Rule~1, $v$ stays taken forever. Only by Rules 1 and~2 can a node be taken at the end of its wake-up. If $v$ has applied Rule~1 in this round, the two nodes already pointed at each other, and by~(a), they still do.

If $v$ has applied Rule~2, it points at a seeking node~$u$ that has sent it a request. Can $u$ have turned to another node in the same round? Before this round, $v$ did not point at~$u$, because otherwise Rule~1 would have fitted~$v$. Hence $u$ and~$v$ did not point at each other. Node~$u$ sent its request to~$v$, so it pointed at~$v$ and at nobody else, and Rule~1 did not fit~$u$ either. Nobody sends a request to a seeking node, so Rules 2 and~3 did not fit it. If $u$ was awake, it has therefore applied Rule~4, by which a node that sends a request keeps its pointer. Hence $u$ still points at~$v$ at the end of this round.

For~(c), let $v$ be a candidate at the beginning of a round, and let $u$ be a neighbour of~$v$ that is not a candidate and wakes up in this round. A node becomes a candidate only by Rule~5, which it applies only if none of the first four rules fits. But since the neighbour~$v$ of~$u$ is a candidate, Rule~4 fits~$u$ if none of the first three rules does. Hence $u$ does not become a candidate.
\end{proof}

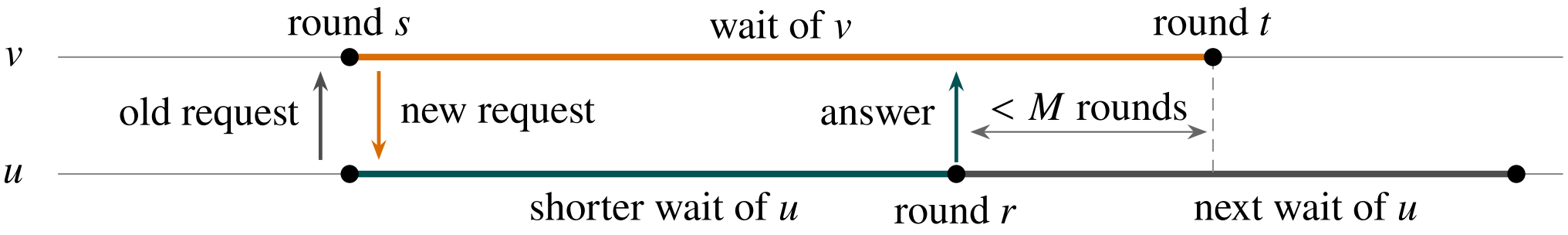
\begin{figure}[H]
\centering
\begin{tikzpicture}[x=1cm,y=1cm,font=\small,>={Stealth[length=1.7mm]}]
\draw[black!45] (-1.3,1) -- (11.6,1) (-1.3,0) -- (11.6,0);
\node[anchor=east] at (-1.45,1) {$v$};
\node[anchor=east] at (-1.45,0) {$u$};
\draw[orange!85!black,line width=1.6pt] (1.2,1) -- (8.6,1);
\draw[teal!65!black,line width=1.6pt] (1.2,0) -- (6.4,0);
\draw[black!70,line width=1.6pt] (6.4,0) -- (11.2,0);
\draw[black!45,densely dashed] (8.6,1) -- (8.6,0);
\foreach \x/\y in {1.2/1,8.6/1,1.2/0,6.4/0,11.2/0} \fill (\x,\y) circle[radius=2.2pt];
\node[above] at (1.2,1.05) {round $s$};
\node[above] at (8.6,1.05) {round $t$};
\node[below] at (6.4,-.05) {round $r$};
\node[above] at (4.9,1.02) {wait of $v$};
\node[below] at (3.9,-.02) {shorter wait of $u$};
\node[below] at (9.4,-.02) {next wait of $u$};
\draw[->,black!70,line width=.9pt] (.95,.12) -- (.95,.88);
\node[left] at (.9,.5) {old request};
\draw[->,orange!85!black,line width=.9pt] (1.45,.88) -- (1.45,.12);
\node[right] at (1.5,.5) {new request};
\draw[->,teal!65!black,line width=.9pt] (6.4,.1) -- (6.4,.88);
\node[left] at (6.35,.5) {answer};
\draw[<->,black!60] (6.52,.36) -- (8.55,.36) node[midway,above=-1pt,black] {$<M$ rounds};
\end{tikzpicture}
\caption{Nodes $v$ and~$u$ in Lemma~\ref{lem:plusreply} if $u$ is not taken after round~$s$. Dots are wake-ups.}\label{fig:reply}
\end{figure}

\noindent What happens to a node~$v$ that accepts a request by Rule~3 but gets no partner? This happens only if the sender~$u$ of this request turns to another node in the same round. As in Figure~\ref{fig:chain}c), node~$v$ may now send a request to~$u$ itself. In the next lemma, we show that $u$ then wakes up before~$v$, as in Figure~\ref{fig:reply}, and we describe what $v$ finds when it wakes up again.
\begin{lemma}\label{lem:plusreply}
Let $s<t$ be the rounds of two consecutive wake-ups of a node~$v$ such that at the end of round~$s$, $v$ is replying, has no partner and points at~$u$.
\begin{enumerate}[label=(\alph*),nosep]
\item In round~$s$, $u$ was awake as well, and at the beginning of this round, $u$ sent a request to~$v$.
\item At the end of round~$s$, $u$ is taken or $v$ sends a request to~$u$. In the second case, $u$ is awake in exactly one of the rounds $s+1,\ldots,t$, and this is one of the last $M$ rounds before round~$t$.
\item At the beginning of round~$t$, $v$ sends no request. If $t>L+M$, then $u$ is taken or the partner of~$v$ at this time.
\end{enumerate}
\end{lemma}
\begin{proof}
We begin with~(a). Node~$v$ is replying at the end of round~$s$, and this is possible only after Rule 1 or~3. After Rule~1, $v$ and the node at which it points would point at each other, so $v$ would have a partner. Hence $v$ has applied Rule~3, by which it has accepted the request of~$u$. We show by contradiction that $u$ was awake in round~$s$. Suppose that it slept. Then it still points at~$v$ at the end of this round and is the partner of~$v$. This contradicts the assumption that $v$ has no partner.

We now prove~(b). First, we show that $u$ is taken or gets a request from~$v$ at the end of round~$s$. Node~$u$ was awake in round~$s$ and no longer points at~$v$, because $v$ has no partner. It sent a request at the beginning of the round, so one of Rules 1 to~4 fitted. By Rules 1 and~4, it would have kept its pointer, so it has applied Rule 2 or~3. After Rule~2, it is taken. After Rule~3, it is replying and points at a node~$z$ whose request it has accepted. At the beginning of the round, $z$ thus asked~$u$, and $u$ asked~$v$. Both requests were accepted by Rule~3, so the three nodes were all candidates or all replying. By Definition~\ref{def:plusrequest}, the identifiers of $z$, $u$ and~$v$ therefore increase in this order or decrease in this order. The new pointers lead back from $v$ to~$u$ and from $u$ to~$z$, so $v$ and~$u$ look in the same direction. Both of them are replying, so by Definition~\ref{def:plusrequest}(c), $v$ sends a request to~$u$.

In this second case, we now look at the next wake-ups. Both clocks were set in round~$s$. The wait of~$u$ is shorter than the wait of~$v$, and the difference is $|\mathrm{ID}(v)-\mathrm{ID}(u)|<M$. Hence $u$ wakes up in one of the last $M$ rounds before round~$t$. It does not wake up a second time by round~$t$, because two waits of~$u$ take at least $2(L-2M+1)$ rounds. Since $L\ge3M$, this is more than $L-M$, and the wait of~$v$ is less than $L-M$.

For~(c), we first show that $v$ sends no request at the beginning of round~$t$. If $u$ is taken at the end of round~$s$, it stays taken by Lemma~\ref{lem:plusbasic}(b) and gets no requests. Otherwise, by~(b), $u$ wakes up exactly once while $v$ sleeps, in a round~$r$, and it gets the request of~$v$. If it applies Rule 1 or~2, it becomes taken, because by Rule~1, a replying node stays replying only if it gets no request. If it applies Rule~3, it accepts the request of a replying node~$y$ that looks in the same direction as $v$ and~$u$. Since $u$ now points back at~$y$, it has changed its direction, while $v$ still looks in the old one. In all cases, $v$ sends no request at the beginning of round~$t$.

Now let $t>L+M$, and suppose that $u$ is not taken at the beginning of round~$t$. By Lemma~\ref{lem:plusbasic}(b), it was not taken after its earlier wake-ups either. In round~$r$, it has therefore accepted the request of a replying node~$y$ by Rule~3, as above. We show that $y=v$. This is enough, because $v$ sleeps in round~$r$ and still points at~$u$, so $u$ becomes its partner. Since $r\ge t-M>L$, node~$y$ has already woken up before round~$r$. Let $s'$ be its last wake-up before this round. After round~$s'$, node~$y$ is replying and points at~$u$. It has no partner, because otherwise $u$ and~$y$ would point at each other forever by Lemma~\ref{lem:plusbasic}(a), and Rule~1 would fit~$u$ in round~$r$. We can therefore use (a) and~(b) for $y$ and~$s'$ as well. Since $u$ was not taken after round~$s'$, the second case of~(b) holds. By~(a), $u$ was awake in both rounds $s$ and~$s'$. Node~$v$ does not wake up between the rounds $s$ and~$r$, and node~$y$ does not wake up between the rounds $s'$ and~$r$, so by~(b), round~$r$ is the next wake-up of~$u$ after round~$s$ and also after round~$s'$. Hence $s'=s$, and by~(a), $u$ sent requests to both $v$ and~$y$ at the beginning of this round. But a node sends at most one request at a time, so $y=v$.
\end{proof}

\noindent With this lemma, we can now show for every sender that after round~$L$, its request is no longer open when it wakes up again.
\begin{lemma}\label{lem:plusanswer}
Let a node~$v$ wake up in a round $t>L$. At the beginning of this round, $v$ sends no request, and if it is seeking, it points at a taken node.
\end{lemma}
\begin{proof}
Since $t>L$, node~$v$ has already woken up before. Let $s$ be its last wake-up before round~$t$. We go through the four possible statuses of~$v$ at the beginning of round~$t$. If $v$ is taken, it never sends a request. If $v$ is replying and has no partner, it sends no request by Lemma~\ref{lem:plusreply}(c). Suppose that $v$ is replying and has a partner. A replying node can only ask a replying node that looks in the same direction, but two nodes that point at each other look in different directions. Hence $v$ sends no request either. It remains to consider a seeking node and a candidate.

For both of them, we use the following. If $v$ sends a request to a node~$u$ at the end of round~$s$, then $u$ wakes up before round~$t$, while $v$ still sleeps, and gets this request. This is clear if $u$ has not woken up yet, because then it wakes up by round~$L$. Otherwise, the clock of~$u$ shows at most its wait, and this is shorter than the wait to which $v$ has just set its clock.

\emph{Case 1. Node~$v$ is seeking.} In round~$s$, it has applied Rule~4 and points at a node~$u$ since then. At the beginning of this round, $u$ was a candidate, or it was replying and got a request from~$v$. A candidate never becomes seeking, and a replying node with a request applies one of the first three rules. At the end of round~$s$, $u$ is therefore taken, or it gets a request from the seeking node~$v$. In the second case, $u$ wakes up before round~$t$ and becomes taken by Rule 1 or~2. In both cases, $u$ was not taken at the beginning of round~$s$, so it has become taken at a wake-up. By Lemma~\ref{lem:plusbasic}(b), it is still taken in round~$t$.

\emph{Case 2. Node~$v$ is a candidate.} We show by contradiction that $v$ sends no request. Suppose that it sends one to a node~$u$ at the beginning of round~$t$. Then $u$ is also a candidate. By Lemma~\ref{lem:plusbasic}(c), it has been one since the end of round~$s$, because $v$ has been a candidate since then. Hence $v$ already sent its request at the end of round~$s$, and $u$ got it before round~$t$. But then $u$ applied one of the first three rules and stopped being a candidate. This contradicts the fact that $u$ has been a candidate since the end of round~$s$.
\end{proof}

\subsection{Counting the wake-ups}\label{subsec:pluscounting}

By Lemma~\ref{lem:plusanswer}, the sender of a request always sleeps when it gets its answer after round~$L$. From then on, accepting a request therefore always leads to a pair. Lemma~\ref{lem:plussettled} plays the role of Lemmas \ref{lem:done} and~\ref{lem:settled}, and Lemma~\ref{lem:plusdifferent} the role of Lemma~\ref{lem:different}.
\begin{lemma}\label{lem:plussettled}
The following two properties hold in every execution of algorithm \MatchPlus.
\begin{enumerate}[label=(\alph*),nosep]
\item A node that applies Rule 1, 2 or~3 in a round $t>L$ is \emph{settled} at the end of this round.
\item A node that is \emph{settled} at the end of a round $t\ge L$ stays \emph{settled} forever.
\end{enumerate}
\end{lemma}
\begin{proof}
We begin with~(a). By each of these rules, the node becomes or stays taken or replying, so we only have to show that it has a partner. After Rule~1, this is true by Lemma~\ref{lem:plusbasic}(a). After Rule 2 or~3, the node points at the sender of a request. By Lemma~\ref{lem:plusanswer}, this sender was not awake in round~$t$, so it still points back.

We now prove~(b). Let $v$ be a node that is \emph{settled} at the end of round~$t$. By Definition~\ref{def:plussettled}, this means that $v$ is taken or replying and has a partner, or that $v$ is a candidate without a partner and no neighbour of~$v$ with a smaller identifier is a candidate. In the first case, the pair lasts forever by Lemma~\ref{lem:plusbasic}(a), and by Rule~1, $v$ stays taken or replying.

In the second case, no neighbour with a smaller identifier becomes a candidate as long as $v$ is one, by Lemma~\ref{lem:plusbasic}(c). A candidate can only ask a candidate with a smaller identifier, so during this time, $v$ sends no request and Rule~4 never fits. Hence $v$ stays a candidate until it applies one of the first three rules. Then it is \emph{settled} by~(a), and we are in the first case.

Moreover, $v$ gets no partner while it is still a candidate, and we show this by contradiction. Suppose that it gets a partner~$w$ during this time. Node~$v$ can only keep its pointer or change it to~$0$, so $w$ is awake in the round in which the pair is formed, and at its end, $w$ is taken or replying and points at~$v$. It has not accepted a request of~$v$, because there is none, so it has applied Rule~1. Hence the two nodes already pointed at each other before this round. They were not a pair yet, so $w$ was a candidate or seeking. By Lemma~\ref{lem:plusanswer}, it sent no request to the candidate~$v$. By Definition~\ref{def:plusrequest}, $w$ was therefore a candidate with a smaller identifier than~$v$. This contradicts the second case, in which $v$ has no such neighbour.
\end{proof}

\noindent As in Section~\ref{subsec:counting}, we call a wake-up of a node after round~$L$ an attempt if the node is still not \emph{settled} afterwards. In the next lemma, we show that an attempt rules out the neighbour at which the node has pointed until then. For a replying node, this is guaranteed only after round~$L+M$.
\begin{lemma}\label{lem:plusdifferent}
Let a node~$v$ make an attempt in a round~$t$, where $t>L+M$ if $v$ is replying at the beginning of this round. Then $v$ points at a neighbour~$x$ at the beginning of round~$t$. In this attempt and in all later ones, $v$ chooses a neighbour different from~$x$.
\end{lemma}
\begin{proof}
We first show that in every attempt, $v$ chooses a neighbour that is not taken. Then we look at the neighbour~$x$ at which $v$ points at the beginning of round~$t$, and we show that $v$ never chooses it again. For this, we distinguish whether $v$ is a candidate at this time.

We begin with what the lemmas say about an attempt. By Lemma~\ref{lem:plussettled}, a node that makes an attempt was not \emph{settled} before it either, and it applies none of the first three rules. After the attempt, it is therefore seeking or a candidate, and once it is a candidate, it stays one in all later attempts. Every node has already woken up by the end of round~$L$, so from then on, Lemma~\ref{lem:plusbasic}(b) holds for all taken nodes.

We now show that in every attempt, $v$ chooses a neighbour that is not taken. By Lemma~\ref{lem:plusanswer}, $v$ sends no request when it wakes up, so if Rule~4 fits, it chooses a candidate. Suppose now that Rule~4 does not fit. Then $v$ is not a candidate. Otherwise, it would have no partner and no candidate with a smaller identifier as a neighbour, so it would already have been \emph{settled} before the attempt. Hence it applies Rule~5. We show by contradiction that some neighbour with a smaller identifier is not taken, so that $v$ chooses such a neighbour. Suppose that all these neighbours are taken. Then they have partners by Lemma~\ref{lem:plusbasic}(b), and $v$ is not one of these partners, because Rule~1 does not fit~$v$. By Rule~5, $v$ becomes a candidate and points at one of these taken neighbours or at nobody, so it still has no partner. None of its neighbours with a smaller identifier is a candidate, so $v$ is \emph{settled} after this round. This contradicts the assumption that it makes an attempt.

It remains to show that at the beginning of round~$t$, $v$ points at a neighbour~$x$ that it never chooses again. Suppose first that $v$ is not a candidate at this time. It is not taken either, because otherwise it would be \emph{settled} by Lemma~\ref{lem:plusbasic}(b). If $v$ is seeking, it points at a taken node~$x$ by Lemma~\ref{lem:plusanswer}. If $v$ is replying, it applied Rule 1 or~3 at its last wake-up, so it points at a neighbour~$x$. It has no partner, because Rule~1 does not fit, so $x$ is taken by Lemma~\ref{lem:plusreply}(c). In both cases, $x$ stays taken by Lemma~\ref{lem:plusbasic}(b), so $v$ does not choose it in this attempt or in a later one.

Suppose now that $v$ is a candidate. It has no partner, because Rule~1 does not fit. Since it is not \emph{settled}, some neighbour~$y$ with a smaller identifier is a candidate. Let $s$ be the last wake-up of~$v$ before round~$t$. Since the end of round~$s$, $v$ has been a candidate, and by Lemma~\ref{lem:plusbasic}(c), $y$ has been one, too. If $v$ was already a candidate at the beginning of round~$s$, then so was~$y$ by the same lemma, and $v$ applied Rule~4. Otherwise, $v$ became a candidate by Rule~5. In both cases, it has pointed at a neighbour~$x$ with a smaller identifier since then. By Lemma~\ref{lem:plusanswer}, $v$ sends no request to~$x$ at the beginning of round~$t$, so $x$ is not a candidate. By Lemma~\ref{lem:plusbasic}(c), it does not become one as long as $v$ is a candidate. In this attempt and in all later ones, $v$ applies Rule~4 and chooses only candidates, so it never chooses~$x$.
\end{proof}

\noindent In Section~\ref{subsec:counting}, we counted only the neighbours at which a node points after its attempts. Now we can also count the neighbour at which it points before them, and this saves one period of $L$ rounds.
\begin{theorem}\label{thm:plus}
For every integer $L\ge3M$, \MatchPlus{} is a deterministic self-stabilizing algorithm for maximal matching. It stabilizes within $(\Delta+1)L$ rounds, and in these rounds each node wakes up at most $\lceil(\Delta+1)L/(L-2M+1)\rceil$ times.
\end{theorem}
\begin{proof}
All waits are at least $L-2M+1$, so by Fact~\ref{fact:pluslegit}, we only have to show that all nodes are \emph{settled} after $(\Delta+1)L$ rounds. If $\Delta=0$, every node is \emph{settled} after its first wake-up. For $\Delta\ge1$, we show this by contradiction. Suppose that some node~$v$ is not \emph{settled} at the end of round $(\Delta+1)L$. By Lemma~\ref{lem:plussettled}(b), all wake-ups of~$v$ in the rounds $L+1,\ldots,(\Delta+1)L$ are then attempts.

Every node is awake at least once in any $L$ consecutive rounds. Let $t$ be the last wake-up of~$v$ in the first $2L$ rounds. It is an attempt, and by round $(\Delta+1)L$, at least $\Delta-1$ more attempts follow. We want to use Lemma~\ref{lem:plusdifferent} for all of them, so we check its condition for a replying node. By Lemma~\ref{lem:plussettled}(a), $v$ does not apply Rule 1, 2 or~3 in an attempt, so it is seeking or a candidate afterwards. It can therefore only be replying at the beginning of round~$t$, and in this case, its wait after round~$t$ is at most $L-M$. Its next wake-up comes after round~$2L$, so $t+(L-M)>2L$, and we obtain $t>L+M$.

Between two attempts, $v$ keeps its pointer. By Lemma~\ref{lem:plusdifferent}, the neighbours at which it points at the beginning of round~$t$ and after each of these at least $\Delta$ attempts are therefore all different. Hence $v$ has at least $\Delta+1$ neighbours, which contradicts the maximum degree~$\Delta$.
\end{proof}
\par\medskip\noindent\textbf{Theorem~\ref{thm:stronger}.} \emph{There is a deterministic self-stabilizing algorithm for maximal matching that stabilizes within $\Delta+2$ wake-ups per node and $2M^2(\Delta+1)$ rounds.}
\begin{proof}
We use \MatchPlus{} with $L=2M^2$, which is at least $3M$ because $M\ge2$. A node of degree~$\Delta$ and its neighbours have $\Delta+1$ different identifiers below~$M$, so $\Delta+2\le M$. We obtain
\[
(\Delta+2)(2M-1)\le M(2M-1)<2M^2=L .
\]
This means that $(\Delta+1)L<(\Delta+2)(L-2M+1)$, so each node wakes up at most $\Delta+2$ times in $(\Delta+1)L=2M^2(\Delta+1)$ rounds.
\end{proof}
\noindent With $L=4M$, each node wakes up at most $2\Delta+2$ times in $4M(\Delta+1)$ rounds. If the nodes know~$\Delta$, they can use $L=2M(\Delta+2)$, and then $\Delta+2$ wake-ups per node and $O(\Delta^2M)$ rounds are enough.

Finally, we show that our bound on the number of rounds is exact for \MatchPlus{} and that this algorithm also needs $\Omega(\Delta^2M)$ rounds if each node may wake up only $\Delta+O(1)$ times.

\begin{fact}\label{fact:plustight}
Let $\Delta\ge1$, $M>2\Delta$ and $L\ge3M$. On the complete bipartite graph with $\Delta$ nodes on each side, \MatchPlus{} has an execution that takes at least $(\Delta+1)L$ rounds and in which some node wakes up more than $(\Delta-1)L/(L-2M+\Delta)$ times. If each node wakes up at most $\Delta+C$ times in this execution for some $C\ge0$, then it takes more than $\Delta^2M/(C+1)$ rounds.
\end{fact}

\begin{proof}
We use the same identifiers and the same start as in the proof of Fact~\ref{fact:tight}. There, the seeking nodes $v_i,\ldots,v_\Delta$ choose~$u_i$ in round~$iL$, and $u_i$ then accepts the request of~$v_i$. In \MatchPlus, a seeking node also asks the candidate with the smallest identifier (Rule~4), because the candidate that it asked before, if any, is already taken. A candidate also becomes taken when it accepts the request of a seeking node (Rule~2), and all waits of seeking nodes in this execution are~$L$. Only the candidates have other waits than before, but these waits are still shorter than~$L$. The same pairs therefore appear in the same periods, and the execution takes at least $(\Delta+1)L$ rounds.

The wait of the candidate~$u_\Delta$ is now $L-2M+\Delta$. As in the proof of Fact~\ref{fact:tight}, $u_\Delta$ thus wakes up more than $(\Delta-1)L/(L-2M+\Delta)$ times.

Now let each node wake up at most $\Delta+C$ times. Then $(\Delta-1)L<(\Delta+C)(L-2M+\Delta)$, which is the same as
\[
(C+1)L>(\Delta+C)(2M-\Delta) .
\]
Since $M>2\Delta$, the right-hand side is larger than $\Delta M$, so $L>\Delta M/(C+1)$. The execution thus takes at least $(\Delta+1)L>\Delta^2M/(C+1)$ rounds.
\end{proof}

\end{document}